\documentclass{interact}

\usepackage[numbers,sort&compress]{natbib}
\bibpunct[, ]{[}{]}{,}{n}{,}{,}

\usepackage{url}
\usepackage{array}
\usepackage{float}
\usepackage{adjustbox}
\usepackage[colorlinks=true,citecolor=blue,linkcolor=blue,urlcolor=blue]{hyperref}
\graphicspath{{figures/}}
\suppldatatrue
\begin{document}

\title{Gaussian process forecasting of fiscal revenue: probabilistic forecasts from short annual series}

\author{
\name{Jia Cai\thanks{CONTACT Jia Cai. Email: jcai8@gmu.edu}}
\affil{Department of Statistics, George Mason University, Fairfax, Virginia, USA}
}

\maketitle

\begin{abstract}
Budget offices forecast fiscal revenue from short annual series and many collinear candidate predictors.
Gaussian process (GP) regression suits this setting: it learns a flexible relation between revenue growth
and economic indicators from few observations and returns a full predictive distribution. We give, to our
knowledge, the first out-of-sample evaluation of GP regression for fiscal revenue. A GP that learns the level of growth from a short window carries past growth forward, so
we anchor it on a robust univariate forecast: the theta forecast is the prior mean, and a GP on lagged
indicators selected inside each training window models the deviation from it. Fully Bayesian inference
with Student-$t$ noise guards against overconfidence and outliers, and a conformal layer pooled across
revenue series calibrates the intervals. With its specification fixed on a development period, the
anchored GP is the most accurate covariate-based forecaster and statistically indistinguishable from the
strongest benchmark, the theta method. Its predictive distributions are far better calibrated than those of a
conventional GP. In simulation it is the most accurate forecaster when the indicators carry signal and
stays close to the best benchmark when they do not.
\end{abstract}


\begin{amscode}
62M20; 62G08; 62P20
\end{amscode}

\section{Introduction}\label{sec:intro}

Revenue forecasts are the first number in every budget. They fix how much a government can commit before
the year begins, and their errors are costly in both directions: over-forecasting forces mid-year cuts or
borrowing, under-forecasting leaves programs unfunded, and the two are rarely weighed equally
\cite{krol2013}. Subnational governments face the problem in an unusually hard form. Their forecasts are
built from annual statistical yearbooks, which supply a hundred or more candidate indicators but only a
few decades of observations, and their revenue series are punctuated by tax reforms that change the base
or the sharing rule overnight. Because a budget is planned against a range of outcomes rather than a
single figure, the forecast that matters is an interval, and an interval is useful only if its stated
coverage can be trusted.

Comparative studies of revenue forecasting rarely find a uniformly best method. Williams and
Kavanagh~\cite{williams2016} compare methods on 55 local-government revenue series and find damped-trend
and simple exponential smoothing forecasts the most accurate, with naive forecasts competitive on annual
data. A systematic review of 69 comparative studies of budget forecasting finds that no method
dominates and that evaluation relies almost entirely on point-error measures \cite{kara2026}. Evidence on
machine learning is cautionary: on short series statistical methods are often superior
\cite{makridakis2018}, and a recent treasury study finds that machine-learning methods did not improve
forecasts of a stable tax line and helped only marginally for a volatile one \cite{dtf2024}. In related applied work,
autoregressive integrated moving average (ARIMA) models were more accurate than regression on a
decomposition and than Holt--Winters forecasts for
retail trade in seven European countries \cite{lima2024}, and forecasts of tax-return volumes for the UK
tax authority have been built by combining Bayesian time-series models into an ensemble rather than by
selecting a single specification \cite{panikian2022}. For Chinese local governments the forecasting
problem is shaped by the fiscal institutions of the reform era \cite{xu2011}: tax assignment between the
central and local governments, and local fiscal incentives that tie budget revenue to land and
construction as well as to the measured tax base \cite{han2015}.

Gaussian process (GP) regression \cite{rasmussen2006} is a natural candidate that this literature has not
examined. A GP is nonparametric in its covariates while being governed by a handful of hyperparameters,
exact Bayesian inference is inexpensive at the sample sizes in question, and the model returns a full
predictive distribution rather than a point. GP regression is well established in applied statistics
(see, for example, \cite{deregnaucourt2022}) and has recently entered macroeconomic forecasting and
nowcasting \cite{hauzenberger2025,hauzenberger2024}. To our knowledge --- based on searches of the
English- and Chinese-language literature, including the 69 studies reviewed by Kara and
\c{S}eng\"uler~\cite{kara2026} --- no out-of-sample evaluation of GP regression for fiscal revenue has been
reported. (We mean GP regression used as a nonparametric forecasting model on covariates; latent Gaussian
models, such as spatial random effects in hierarchical models of local public finance, are Gaussian
processes only in a broad sense.)

We provide one, for seven revenue series of the municipality of Shanghai over 1994--2024, with 153
macroeconomic and social indicators as candidate covariates. The question is practical: can a
covariate-rich GP improve on the simple forecasts a budget office could produce without it, in point
accuracy or in calibrated intervals? Answering it credibly takes five design choices, which we regard as
the methodological core of the evaluation. Forecasts are genuinely out of time, with covariate screening
and selection repeated inside every training window. The benchmarks include those known to be hard to
beat on short annual series --- the random walk \cite{meese1983} and the theta method
\cite{assimakopoulos2000,makridakis2020} --- alongside ARIMA, exponential smoothing, penalized regression
and a random forest, all evaluated on identical forecast origins. Distributional forecasts are judged by
proper scoring rules \cite{gneiting2007}. Inference respects the small evaluation sample, through
Diebold--Mariano tests with the correction of Harvey et al.~\cite{harvey1997}, a model confidence set
\cite{hansen2011} and a test for superior predictive ability \cite{hansen2005}. And the same conformal
calibration is applied to every forecaster, the random walk included, so that a calibrated GP is never
compared with an uncalibrated benchmark. A simulation study that mirrors the application's
dimensions complements the single realization the data provide.

The evaluation shows why a conventional GP struggles on such data and how to fix it. A conventional semiparametric GP
learns its drift from the training window: with an autoregression in its mean function and the covariates
in its kernel, it carries the high growth of Shanghai's early sample into a period of sharp deceleration
and over-forecasts on average. Its mean absolute percentage error (MAPE) of $10.33\%$ is
higher than the random walk's $9.50\%$ and the $8.21\%$ of the theta method, which halves the historical
drift, and its intervals are overconfident. We therefore anchor the GP on the theta forecast: the theta
drift is its prior mean, the GP models only the deviation of revenue growth from it, and with uninformative covariates
it returns the theta forecast itself. Priors, fully Bayesian inference and Student-$t$ noise address the
overconfidence.

The remaining choices of the anchored GP were fixed on 2005--2012 under a written protocol, and the model
was then evaluated once on 2013--2024. There the anchored GP attains a MAPE of $8.96\%$ and a continuous ranked
probability score (CRPS) of $6.58$. It is second of twelve forecasters on both and the most accurate of
the six covariate-based forecasters. It is ahead of the random walk on six of seven revenues and of the
conventional GP by 1.4 points, and it is statistically indistinguishable from the theta method ($p=0.20$).
Its own (native) $90\%$ predictive intervals cover $81\%$ of outcomes rather than $66\%$, and its
calibrated intervals are nearly a quarter narrower than the conventional GP's. Its advantage grows with
the horizon: three years ahead
its MAPE is $13.78\%$, against $23.50\%$ for the conventional GP and $17.44\%$ for the random walk. The
simulation study shows when the covariates pay off:
without covariate signal the anchored GP stays within $0.31$ MAPE points of theta, and with it the
anchored GP is the most accurate of six forecasters, ahead of theta in 87 of 100 replications.

We make four contributions.
\begin{enumerate}
  \item We report an out-of-sample evaluation of GP regression for fiscal revenue --- to our knowledge the
  first --- against a full suite of benchmarks on identical forecasts, with proper scores and small-sample
  inference.
  \item We propose a benchmark-anchored semiparametric GP, which nests the theta method, learns only
  covariate-driven deviations from it and falls back to it when the covariates are uninformative. With
  Student-$t$ noise and fully Bayesian hyperparameters, it closes most of the gap between a conventional
  GP and the best benchmark and is the most accurate covariate-based forecaster considered.
  \item We show why per-series conformal intervals fail with few calibration scores --- the quantile is
  the running maximum of past normalized misses --- and use a layer that pools absolute errors across
  revenues, applied identically to every forecaster.
  \item We provide a reproducible protocol --- a development period, a specification frozen before the
  test period, and every variant reported --- together with the data and code.
\end{enumerate}

Section~\ref{sec:method} introduces Gaussian process regression, the conventional and the anchored GP, and
their calibration. Section~\ref{sec:design} describes the evaluation design, Section~\ref{sec:sim} the
simulation study, and Section~\ref{sec:data_analysis} the analysis of the Shanghai data.
Section~\ref{sec:discussion} discusses what the anchoring achieves and what follows for practice, and
concludes. Appendices~\ref{app:data}--\ref{app:vat} give the data sources and further results for both
GPs.
\section{Methodology}\label{sec:method}

\subsection{Gaussian process regression}\label{sec:background}

This subsection sets out what GP regression is and how it produces the forecasts and predictive
distributions evaluated in this paper; Rasmussen and Williams~\cite{rasmussen2006} give a full treatment.

\paragraph{A prior over functions} Ordinary regression posits a functional form --- linear, polynomial or
otherwise --- and estimates its coefficients. A Gaussian process instead places a probability
distribution directly over functions. Writing $f\sim\mathcal{GP}\big(m(x),k(x,x')\big)$ means that for any
finite set of inputs $x_1,\dots,x_n$ the vector $\big(f(x_1),\dots,f(x_n)\big)$ is multivariate normal,
with mean vector $\big(m(x_i)\big)$ and covariance matrix $K$ whose entries are $K_{ij}=k(x_i,x_j)$. The
mean function $m$ states what is expected before any data are seen. The covariance function, or
\emph{kernel}, $k$ states how strongly $f(x)$ and $f(x')$ are expected to move together, as a function of
how close $x$ and $x'$ are. Smoothness, scale and the rate at which the function can change are all
properties of the kernel, so choosing a kernel takes the place of choosing a functional form.

\begin{figure}[tbp]
\centering
\includegraphics[width=\textwidth]{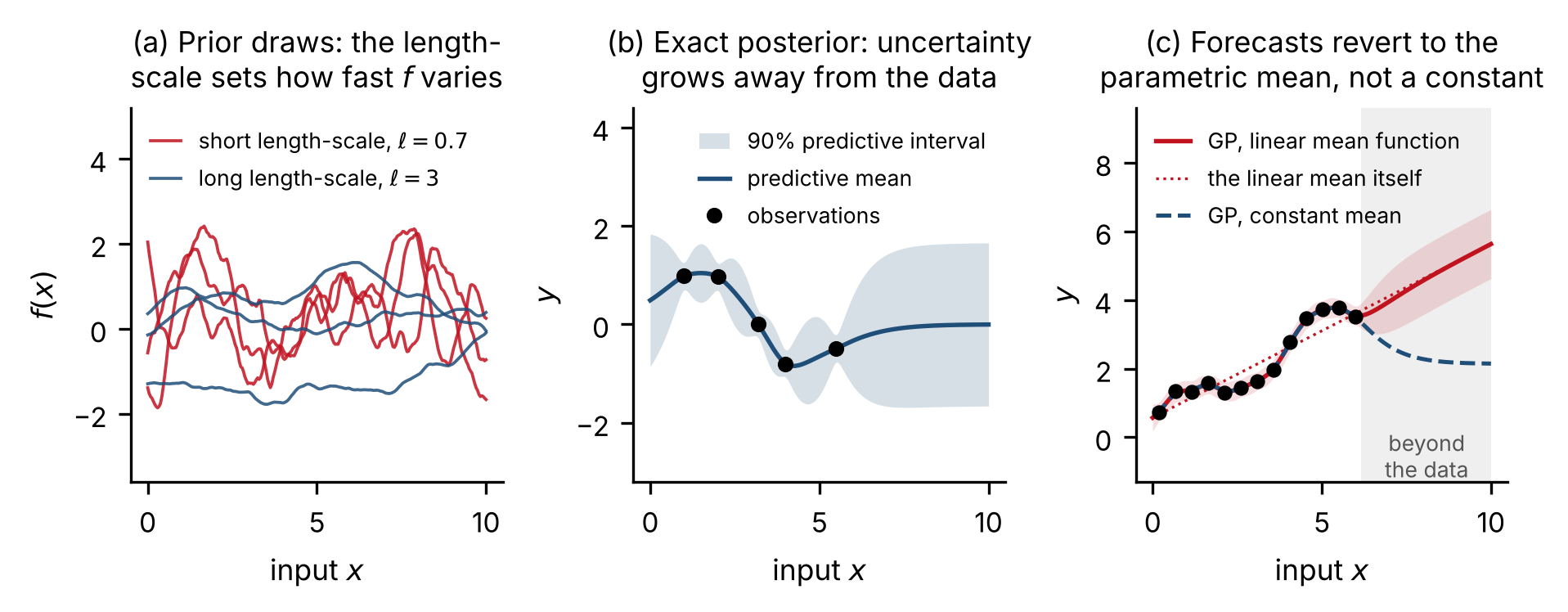}
\caption{Gaussian process regression, illustrated on synthetic data. (a) Draws from GP priors with a
short and a long length-scale. (b) The exact posterior given five observations: the predictive mean
passes near the data, and the $90\%$ predictive interval narrows near observations and widens away from
them, returning to the prior. (c) With a linear mean function estimated jointly with the kernel, the
forecast beyond the data returns to the fitted line; with a constant mean it returns to the constant.
Both GP forecasters of Section~\ref{sec:method} rely on a parametric mean for the same reason.}
\label{fig:primer}
\end{figure}

\paragraph{The Mat\'ern kernel} We use the Mat\'ern kernel with smoothness $3/2$,
\begin{equation}\label{eq:matern}
k_{3/2}(x,x')=\sigma_f^{2}\Big(1+\frac{\sqrt{3}\,\lVert x-x'\rVert}{\ell}\Big)
\exp\!\Big(-\frac{\sqrt{3}\,\lVert x-x'\rVert}{\ell}\Big),
\end{equation}
which has two hyperparameters: the amplitude $\sigma_f$, which sets how far the function ranges, and the
length-scale $\ell$, which sets how far apart two inputs must be before their function values are
nearly unrelated. A short length-scale gives functions that change quickly; a long one gives functions
that are nearly flat over the range of the data (Figure~\ref{fig:primer}a). Sample paths of the
Mat\'ern-$3/2$ kernel are once differentiable, rougher than those of the squared exponential kernel,
which suits economic series; in one dimension a GP with this kernel is equivalent to a linear
stochastic differential equation, that is, to a continuous-time autoregressive model
\cite{hartikainen2010}. Giving each input its own length-scale, known as automatic relevance
determination (ARD), makes the kernel anisotropic. Our main specifications use the isotropic form, with a
single length-scale: with fewer than thirty training years per fit, up to eight inputs and strongly
correlated covariates, the data say little about which input deserves the shorter length-scale. The ARD
form and other kernels appear among the robustness checks (Section~\ref{sec:helps}).

\paragraph{Exact prediction} Suppose the observations are $y_i=f(x_i)+\varepsilon_i$ with independent
noise $\varepsilon_i\sim\mathcal N(0,\sigma_n^2)$. Write $K$ for the kernel matrix of the training
inputs, $\mathbf k_*$ for the vector of covariances between a new input $x_*$ and the training inputs,
and $\mathbf m$ for the vector of prior means at the training inputs. Because the training responses
and $y_*$ are jointly Gaussian, conditioning on the data gives the predictive distribution of $y_*$ in
closed form:
\begin{equation}\label{eq:gppred}
\begin{aligned}
\mathbb E[y_*\mid \mathbf y]&=m(x_*)+\mathbf k_*^{\top}(K+\sigma_n^2I)^{-1}(\mathbf y-\mathbf m),\\
\mathbb V[y_*\mid \mathbf y]&=k(x_*,x_*)-\mathbf k_*^{\top}(K+\sigma_n^2I)^{-1}\mathbf k_*+\sigma_n^2 .
\end{aligned}
\end{equation}
The predictive mean adds to the prior mean a weighted combination of the training residuals, with
weights that decline as $x_*$ moves away from the training inputs. The predictive variance is small
near observed inputs and returns to the prior variance far from them (Figure~\ref{fig:primer}b), so the
model reports more uncertainty where it has less information. Both quantities are exact, with no
sampling or approximation, and every forecast comes with a full Gaussian predictive distribution rather
than a point.

\paragraph{Hyperparameters} The hyperparameters --- the amplitude, length-scale and noise variance, and
any parameters of the mean function --- can be estimated by maximizing the log marginal likelihood
\begin{equation}\label{eq:lml}
\log p(\mathbf y\mid X)=-\tfrac12(\mathbf y-\mathbf m)^{\top}(K+\sigma_n^2I)^{-1}(\mathbf y-\mathbf m)
-\tfrac12\log\lvert K+\sigma_n^2I\rvert-\tfrac n2\log 2\pi .
\end{equation}
The first term rewards fit and the second penalizes complexity, which gives the criterion a built-in
Occam's razor \cite{rasmussen2006}. That guard works well when few hyperparameters are estimated and
less well when there are many, which is one reason we keep the kernel small. One caution matters for
what follows: the predictive variance in \eqref{eq:gppred} treats the estimated hyperparameters as
known, so at small sample sizes it can understate forecast uncertainty. Section~\ref{sec:bayes} replaces
the point estimate by priors and posterior averaging, and Section~\ref{sec:conformal} calibrates the
intervals of every forecaster with the same procedure.

\paragraph{A parametric mean function} The prior mean need not be zero or constant. Setting
$m(x)=\mathbf h(x)^{\top}\boldsymbol\beta$, with $\mathbf h$ a few known functions and
$\boldsymbol\beta$ estimated jointly with the kernel hyperparameters \cite[\S2.7]{rasmussen2006}, gives a
semiparametric model: the parametric part carries the structure the analyst is confident about, and
the GP models what it leaves unexplained. Far from the training data the GP term returns to zero, so the
forecast returns to the parametric mean rather than to a constant (Figure~\ref{fig:primer}c). Both
forecasters of this paper are built this way; they differ in what the parametric part is.

\paragraph{Cost} Exact inference requires factorizing the $n\times n$ matrix $K+\sigma_n^2I$, at cost
$O(n^3)$, and assembling $K$ costs $O(n^2D)$ for $D$ inputs. With at most 28 observations and eight
inputs this is negligible: the 84 maximum-likelihood fits of the application each take a fraction of a
second, and a full posterior sample by Hamiltonian Monte Carlo a few seconds. The approximations
developed for large data sets are not needed, and none is used.

\subsection{A conventional semiparametric GP}\label{sec:gp}

Let $y_t$ denote log revenue and $g_t=y_t-y_{t-1}$ its growth. The conventional specification models
growth as
\begin{equation}\label{eq:gp}
g_t = \beta_0 + \beta_1 g_{t-1} + f(z_t) + \varepsilon_t,\qquad
f\sim\mathcal{GP}\big(0,\;k_{3/2}(z,z')\big),\qquad
\varepsilon_t\sim\mathcal N(0,\sigma_n^2),
\end{equation}
where $z_t$ stacks the selected covariates (Section~\ref{sec:selection}) and indicators for the shock
years 2008, 2016 and 2020 (Section~\ref{sec:data}), and $k_{3/2}$ is the isotropic Mat\'ern kernel
\eqref{eq:matern}, with amplitude $\sigma_f$ and length-scale $\ell$. The autoregressive term is part
of the mean function, and its coefficients are estimated jointly with the kernel hyperparameters by
maximizing the marginal likelihood \eqref{eq:lml}, so the kernel models deviations from the
autoregression rather than competing with it. With $f\equiv0$ the model reduces to a first-order autoregression, AR(1), in growth.
The five free parameters $(\beta_0,\beta_1,\sigma_f,\ell,\sigma_n)$ are estimated in GPyTorch
\cite{gardner2018} with the Adam gradient optimizer (learning rate $0.05$, 130 iterations, gradient norm clipped at 10) from two
initializations, keeping the fit with the higher marginal likelihood. The forecast is
$\hat y_t=y_{t-1}+\hat g_t$, with the predictive mean and variance of \eqref{eq:gppred}.

The specification is nonparametric in the covariates yet governed by five hyperparameters, nests the
benchmark autoregression and returns a predictive distribution. It has one weakness that matters on
these data: the long-run growth it forecasts, $\hat\beta_0/(1-\hat\beta_1)$ plus the covariate effect, is
learned from the training window. When growth decelerates, a window dominated by high-growth years
carries that growth into the forecast. We call this model the \emph{unanchored GP}.

\subsection{Anchoring the GP on a benchmark forecast}\label{sec:anchored}

The theta method \cite{assimakopoulos2000} is a hard-to-beat benchmark for short annual series
\cite{makridakis2020}. It is the most accurate benchmark on these data, in the development period
(Section~\ref{sec:dev}) as in the test period, and its forecast has a simple form. The method averages two
extrapolations of the series: its fitted linear trend, and simple exponential smoothing (an exponentially
weighted average of past values) of a transformed series in which the deviations from that trend are
doubled. Hyndman and Billah~\cite{hyndman2003} showed that the result is simple exponential smoothing with
a drift equal to half the slope of the fitted trend. With the smoothing parameter at one, which is what
maximum likelihood selects at every origin here, its one-step forecast is $y_{t-1}+a_t$, where
$a_t=\tfrac12\hat b_{t-1}$ and $\hat b_{t-1}$ is the least-squares slope of $y_1,\dots,y_{t-1}$ on time.
The \emph{anchored GP} uses that drift as the prior mean of growth and lets the GP model only the
deviation $d_t=g_t-a_t$ of growth from it:
\begin{equation}\label{eq:agp}
\tilde d_t=\beta\,\tilde d_{t-1}+f(z_t)+\varepsilon_t,\qquad f\sim\mathcal{GP}\big(0,\;k_{3/2}(z,z')\big),
\end{equation}
where $\tilde d_t=(d_t-\bar d)/s$ is the deviation centered and scaled within the training window, and
$z_t$ is as in \eqref{eq:gp}. The forecast is
\begin{equation}\label{eq:agpfc}
\hat y_t=y_{t-1}+a_t+s\,\big(\hat\beta\,\tilde d_{t-1}+\hat f(z_t)\big).
\end{equation}
Three features define the design. First, the drift is not learned by the GP: it is the theta drift,
half the historical trend slope with the factor fixed in advance, so it does not follow the average
growth of the training window as the drift of the unanchored GP does. Second, the
window-mean deviation $\bar d$ is not carried into the forecast; it records how far growth exceeded the
anchor in the training years, which is a property of that regime, and carrying it forward would
re-introduce the learned drift the anchor is meant to remove. Third, the model nests the benchmark: with
$f\equiv0$ and $\beta=0$ the forecast is exactly the theta forecast, so when the covariates are
uninformative the posterior shrinks back to it, and the GP has to earn every departure. The persistence
term $\beta\tilde d_{t-1}$ carries part of last year's deviation into the forecast; like the response, it
is measured from its average over the training window, which matters when growth slows
(Section~\ref{sec:vat}). Anchoring
a flexible learner on a statistical forecast follows the hybrid designs that have done well in forecasting
competitions, in which exponential smoothing carries the level and trend and the learner models what is
left \cite{smyl2020}, and the older practice of modeling the residuals of an ARIMA forecast
\cite{zhang2003}. We also consider the random walk as anchor ($a_t=0$).

\subsection{Priors and fully Bayesian inference}\label{sec:bayes}

With 16 to 27 training observations, plug-in estimates of the hyperparameters make the predictive
variance \eqref{eq:gppred} too small, which is the overconfidence documented for the unanchored GP in
Section~\ref{sec:intervals}. The anchored GP therefore places priors on its parameters, in units of the
scaled deviation: $\sigma_f\sim\text{HalfNormal}(0.5)$, which makes a small correction to the anchor the
default; $\ell\sim\text{LogNormal}(\log\sqrt{D},0.75)$ for $D$ standardized inputs;
$\sigma_n\sim\text{HalfNormal}(1)$; and $\beta\sim\mathcal N(0,0.5^2)$. The posterior is sampled by the
No-U-Turn sampler \cite{hoffman2014}, an adaptive form of Hamiltonian Monte Carlo, in NumPyro \cite{phan2019} (one chain, 500 warm-up and 1{,}000
retained draws, target acceptance $0.9$). The noise is Student-$t$ with four degrees of freedom,
represented as a Gaussian scale mixture with latent precision weights, so that a reform year that falls
far from the rest is down-weighted rather than allowed to inflate every other residual
\cite{jylanki2011}. The predictive distribution averages over the posterior draws; for evaluation it is
summarized by a Gaussian with the same mean and variance. Simpler estimation --- the posterior
mode, separately for each revenue or with hyperparameters shared by all seven --- is among the candidates
of Section~\ref{sec:origins}.

\subsection{Covariate screening inside the training window}\label{sec:selection}

Covariates are chosen in two steps inside each training window. First, the 153 covariates are ranked by
absolute correlation with the response \cite{fan2008}, which is growth for the unanchored GP and the
centered deviation $\tilde d_t$ for the anchored GP, and the top 20 are kept. Second, a cross-validated
elastic net \cite{zou2005} is fitted to those 20, and the covariates with nonzero coefficients, at most the
five largest, enter the kernel (the three most correlated if the elastic net selects none). No information from the forecast year enters screening,
selection or standardization. As an alternative to selection, the first two principal components of the
20 screened covariates can enter the kernel instead (targeted factors \cite{bai2008,stock2002}). The
selected covariates are a forecasting device: their identities change from origin to origin, and we make
no claim that they are revenue drivers. For the unanchored GP, each revenue draws on 13 to 20 distinct
covariates over the twelve origins, consecutive origins share on average half of their selections, and
only three revenues retain any covariate at every origin (Table~\ref{tab:turnover} in Appendix~\ref{app:gp}).

\subsection{Conformal calibration with few calibration scores}\label{sec:conformal}

A forecaster's own predictive intervals, which we call \emph{native}, are unreliable at this sample size,
so the intervals of every forecaster are recalibrated by the same conformal procedure
\cite{vovk2005,lei2018}. Conformal prediction sets the half-width of an interval from an empirical
quantile of scores computed from the forecaster's past errors, rather than from the model's predictive
variance alone. It
guarantees coverage without distributional assumptions when the scores are exchangeable, and it is
increasingly used in applied work (for example, \cite{graziadei2025}). We use two layers, each applied to every forecaster.

\paragraph{Per-series layer} At origin $t$ the normalized scores $r_u=|y_u-\hat y_u|/\hat\sigma_u$ of the
$c$ earlier origins $u<t$ of the same revenue are collected and, with $r_{(j)}$ the $j$-th smallest of
them, the $90\%$ interval is
\begin{equation}\label{eq:conf}
\hat y_t \pm \hat q_t\,\hat\sigma_t,\qquad \hat q_t = r_{(j_c)},\qquad
j_c=\min\big\{\lceil 0.9\,(c+1)\rceil,\ c\big\}.
\end{equation}
Normalizing by each forecaster's own predictive standard deviation $\hat\sigma_t$ lets interval width
vary with the forecaster's stated uncertainty. The finite-sample behavior of \eqref{eq:conf} matters
because the calibration sets are small. Let $r_{c+1}$ be the score of the forecast to be covered. If the
$c+1$ scores are exchangeable, the rank of $r_{c+1}$ among them is uniform, so
$\mathbb P\{r_{c+1}\le r_{(j)}\}\ge j/(c+1)$ \cite{vovk2005,lei2018}. A $90\%$ guarantee requires
$j=\lceil 0.9(c+1)\rceil$, which exceeds $c$ whenever $c<9$; in that case the exact conformal interval is
unbounded, and capping $j$ at $c$, as in \eqref{eq:conf}, guarantees $c/(c+1)$ instead. For $c=9,10,11$
the formula gives $j=c$ as well. With $c=4,\dots,11$, as here, the interval is always set by the largest
past score --- the layer carries forward the worst normalized miss to date --- and its guaranteed coverage
rises from $80\%$ to $92\%$ over the evaluation period.

\paragraph{Pooled layer} Because log errors are comparable across revenues, the absolute errors
$|y_u-\hat y_u|$ of all seven revenues at earlier origins form one calibration set, of $7c$ scores, and
the interval is $\hat y_t\pm\hat q_t$ with $\hat q_t$ the conformal quantile of that set, which with equal
weights is its $\lceil 0.9\,(7c+1)\rceil$-th smallest score. Absolute scores
avoid dividing by a predictive standard deviation that may not track the errors, and pooling makes the
quantile an interior order statistic rather than the running maximum. The layer allows recency weights
$\rho^{t-u}$ on the scores, as in conformal prediction beyond exchangeability \cite{barber2023}; the
development period of Section~\ref{sec:origins} selected $\rho=1$, that is, equal weights.

Exchangeability itself fails under serial dependence and structural change, for which the available
guarantees are approximate or asymptotic \cite{chernozhukov2018,xu2021} and adaptive procedures have been
proposed \cite{gibbs2021,zaffran2022}. These are reasons to read reported coverage as indicative and to
rank intervals by a proper score, which rewards sharpness subject to calibration \cite{gneiting2007b}, as
we do (Section~\ref{sec:scores}).

\section{Forecast evaluation design}\label{sec:design}

\subsection{Development and test periods}\label{sec:origins}

Every forecaster predicts $y_t$ from information through year $t-1$. The \emph{test period} has target
years $t=2013,\dots,2024$, twelve forecasts per revenue. Models are refitted at every origin on an
expanding window of all earlier years \cite{tashman2000,bergmeir2012}, so training windows contain
between 16 and 28 annual observations. Accuracy is evaluated excluding the shock years 2016 and 2020,
whose magnitudes no method can anticipate before they enter the training window, which leaves 70
revenue-years; we also report results including them. Conformal intervals use four origins of burn-in, so
they are evaluated from 2017 onward: seven years per revenue after excluding 2020, and 49 in total. The
primary horizon is one year, the horizon of an annual budget; two- and three-year horizons are examined in
Section~\ref{sec:horizons}.

The anchored GP was designed after the unanchored GP had been evaluated on the test period, so the idea of
anchoring is informed by those results. To limit the optimism this creates, everything else about it was
fixed on a \emph{development period}, the one-step forecasts for target years 2005--2012 (scored without
the shock year 2008, 49 revenue-years), under a written protocol whose rules were recorded before any
development or test run (included in the replication files). The protocol made three choices, in
order, each by a score defined in Section~\ref{sec:scores}:
\begin{enumerate}
  \item the anchor (theta or random walk) and the inputs (selected covariates or two targeted factors), by
  the lowest development MAPE;
  \item the estimation (posterior mode per revenue, posterior mode pooled across revenues, or the
  No-U-Turn sampler with Gaussian or Student-$t$ noise), by the lowest development CRPS;
  \item the recency weight $\rho\in\{1,0.9,0.8,0.7\}$ of the pooled conformal layer, by the lowest
  development interval score.
\end{enumerate}
The chosen specification was then evaluated once on the test period, and every candidate is reported
(Table~\ref{tab:variants} in Appendix~\ref{app:agp}). A second round under the same rules, run after the
first, is reported in Section~\ref{sec:round2}.

\subsection{Benchmarks}\label{sec:benchmarks}

Eleven forecasters are compared with the anchored GP on the same origins, each returning a Gaussian
predictive distribution for $y_t$:
\begin{itemize}
  \item \emph{Unanchored GP}: the semiparametric GP of Section~\ref{sec:gp}.
  \item \emph{Random walk}: $\hat y_t=y_{t-1}$, with standard deviation equal to the root mean square of
  all past growth rates. Because the random walk has no parameters, its past errors are exactly the past
  growth rates and are honest out-of-sample errors at every date.
  \item \emph{Random walk with drift}: $\hat y_t=y_{t-1}+\bar g$, with $\bar g$ the mean of past growth.
  \item \emph{Theta}: the method of Assimakopoulos and Nikolopoulos~\cite{assimakopoulos2000} with
  $\theta=2$, in statsmodels. The smoothing parameter is estimated at $1.00$ at every origin, so the
  forecast is $y_{t-1}$ plus half the trend slope, which is $0.46$--$0.57$ of mean past growth; it agrees
  with the anchor of the anchored GP to within $10^{-4}$.
  \item \emph{Damped exponential smoothing} (damped ETS in the tables and figures): additive errors and an additive damped trend, fitted by
  maximum likelihood \cite{gardner1985,hyndman2002}.
  \item \emph{ARIMA(1,1,1)} on log revenue, without drift, by maximum likelihood.
  \item \emph{AR(1), no covariates}: the unanchored GP's parametric mean alone, $g_t$ regressed on
  $g_{t-1}$ and the shock indicators by least squares.
  \item \emph{GP, AR term in kernel}: the unanchored GP with $g_{t-1}$ moved from the mean function into
  the kernel's inputs and a constant mean, with everything else held fixed.
  \item \emph{Elastic net}: the screening-stage elastic net, on the 20 screened covariates, used directly
  as the forecaster.
  \item \emph{Random forest} \cite{breiman2001}: 500 trees on the unanchored GP's inputs, with predictive
  standard deviation from the out-of-bag error.
  \item \emph{GP--ARIMA combination}: the equal-weight average of the unanchored GP and ARIMA forecasts.
  Equal weights are preferred to estimated weights when few evaluation origins are available
  \cite{bates1969,stock2004,smith2009,claeskens2016}.
\end{itemize}

\subsection{Scores and tests}\label{sec:scores}

Point accuracy is the absolute percentage error of the level forecast,
$100\,|e^{\hat y_t}-e^{y_t}|/e^{y_t}$, averaged (MAPE) and as a median. Distributional accuracy is the
continuous ranked probability score (CRPS) of the predictive distribution on the log scale
\cite{gneiting2007}. For a predictive distribution function $F$ and an outcome $y$ it is
$\int\{F(x)-\mathbf 1(x\ge y)\}^2\,dx$, which reduces to the absolute error when the forecast is a single
point and rewards distributions that are both calibrated and concentrated. For the Gaussian predictive
distributions used here, with mean $\mu$ and standard deviation $\sigma$, it has the closed form
\begin{equation}\label{eq:crps}
\mathrm{CRPS}=\sigma\Big\{z\big(2\Phi(z)-1\big)+2\varphi(z)-\frac{1}{\sqrt{\pi}}\Big\},\qquad
z=\frac{y-\mu}{\sigma},
\end{equation}
with $\Phi$ and $\varphi$ the standard normal distribution and density functions. Interval accuracy is the
interval score for the $90\%$ interval $[l,u]$,
$(u-l)+\tfrac{2}{\alpha}(l-y)_+ + \tfrac{2}{\alpha}(y-u)_+$ with $\alpha=0.1$
\cite{winkler1972,gneiting2007}: the width of the interval plus a penalty for an outcome that falls
outside it. Both scores are reported on the log scale multiplied by 100, in units we call log points, so
they read approximately as percentage points; lower is better.

Pairwise comparisons use the Diebold--Mariano test \cite{diebold1995}, which asks whether the mean
difference in loss between two forecasters is zero, with the small-sample correction of
Harvey et al.~\cite{harvey1997}. We read its results as comparisons of forecasts rather than of models
\cite{giacomini2006,diebold2015} and report it in two forms. The first pools all revenue-years as if they
were independent. The second uses the cross-revenue average loss differential in each year, which allows
for the common shocks that hit all revenues in the same year but leaves only ten observations (seven for
interval scores). The model confidence set of Hansen et al.~\cite{hansen2011} is the set of forecasters
that contains the best one with a given confidence; we compute it with the $T_{\max}$ statistic, with
losses averaged across revenues within year and a bootstrap that resamples whole years (20{,}000
replications). Because nine anchored-GP candidates were examined, Hansen's test for superior predictive
ability \cite{hansen2005} asks whether any of them beats the theta method once the search over candidates
is allowed for, on the same year-averaged losses. With ten evaluation years per revenue
these procedures have little power, and we read a non-rejection as absence of evidence rather than as
equivalence.

\section{Simulation study}\label{sec:sim}

The application offers a single realization with ten evaluation years per revenue. To see which of its
findings are properties of the methods rather than of the Shanghai data, we simulate series with the
application's dimensions and apply the identical forecasting and calibration pipeline to them.

\subsection{Design}\label{sec:sim_design}

\begin{figure}[tbp]
\centering
\includegraphics[width=\textwidth]{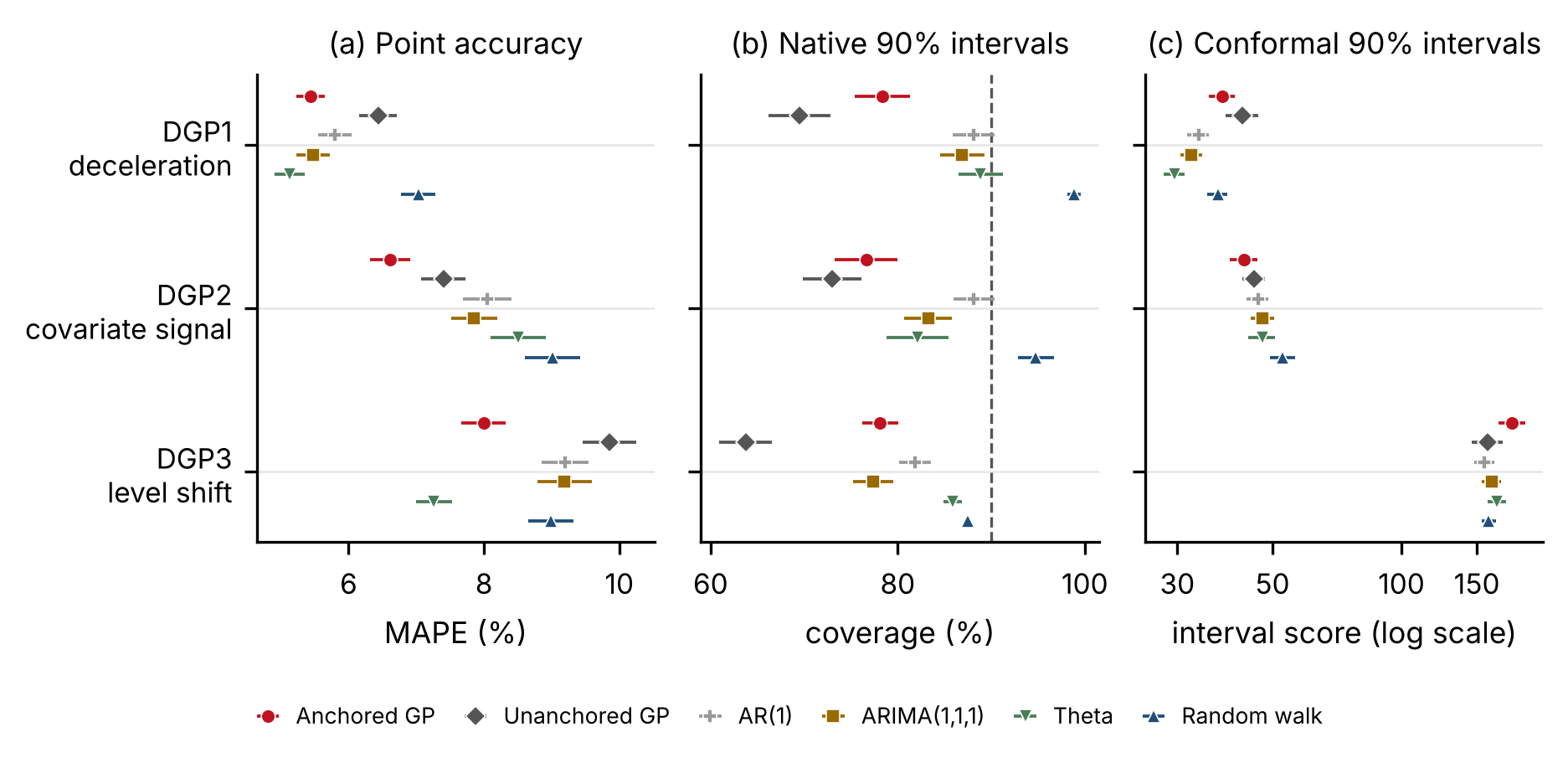}
\caption{Simulation study, 100 replications of each data-generating process. (a) MAPE. (b) Coverage of the
forecasters' native $90\%$ intervals; the dashed line marks the nominal level. (c) Interval score of the
conformal $90\%$ intervals, on a log scale. Bars are $95\%$ Monte Carlo intervals.}
\label{fig:sim}
\end{figure}

Each replication generates 31 years of log revenue $y_t$ and $p=50$ candidate covariates. Growth follows
\begin{equation}\label{eq:sim}
g_t=\mu_t+\phi\,(g_{t-1}-\mu_{t-1})+\sigma e_t,\qquad e_t\sim\mathcal N(0,1),
\end{equation}
with $\phi=0.3$, $\sigma=0.06$ and mean growth $\mu_t$ falling linearly from $16\%$ to $4\%$ a year over the
sample, which mimics the deceleration of the Shanghai revenues (Section~\ref{sec:data}). The covariates
are standardized growth-type series $x_{jt}\propto 0.6\,\eta_t+0.8\,\xi_{jt}$, built from a common factor $\eta_t$
and idiosyncratic components $\xi_{jt}$ that are independent AR(1) processes with coefficient $0.5$, so that they
are correlated with one another like macroeconomic indicators; as in the application, they enter the
forecasters with a one-year lag. Three data-generating processes (DGPs) are considered:
\begin{itemize}
  \item \emph{DGP1, deceleration}: equation~\eqref{eq:sim} as it stands, so that no covariate carries
  signal.
  \item \emph{DGP2, covariate signal}: growth gains $0.04\,x_{1,t-1}+0.05\tanh(1.5\,x_{2,t-1})$. One
  covariate acts linearly and one nonlinearly; together they account for about half of the variance of the
  growth innovations.
  \item \emph{DGP3, level shift}: DGP1 with a one-off increase of $0.35$ in growth, a permanent shift of 35
  log points in the level, in the fifth evaluation year. That year is the first with a conformal interval,
  so the shift enters every later calibration set, as the 2017 rebound of value-added tax plus
  business tax (VAT$+$BT) does in the application.
\end{itemize}
In each replication the last twelve years are forecast one step ahead from expanding windows by six
forecasters: the anchored GP of Section~\ref{sec:anchored}, the unanchored GP of Section~\ref{sec:gp}, the
AR(1), ARIMA(1,1,1), theta and the random walk. The anchored GP is used in its posterior-mode form with
Gaussian noise (the first candidate of the protocol; Section~\ref{sec:dev}), because sampling the posterior at all 3{,}600 forecast
origins of the study would take too long. Both GPs select covariates inside each training window as in
Section~\ref{sec:selection}, without shock indicators. Intervals are calibrated by the per-series layer of
Section~\ref{sec:conformal} after four origins of burn-in, which leaves eight calibrated forecasts per
replication with between four and eleven calibration scores, as in the application. Each DGP is
replicated 100 times. Table~\ref{tab:sim} reports averages over replications, and Figure~\ref{fig:sim}
adds $95\%$ Monte Carlo intervals.

\begin{table}[tbp]
\tbl{Simulation study: one-step-ahead accuracy and $90\%$ intervals, averaged over 100 replications of
each data-generating process.}
{\setlength{\tabcolsep}{3.6pt}\begin{tabular}{@{}lrrrrrrrr@{}}
\toprule
 & & & \multicolumn{2}{c}{Coverage, 90\% (\%)} & \multicolumn{2}{c}{Conformal 90\%} & \multicolumn{2}{c}{Beats RW (\%)} \\
\cmidrule(lr){4-5}\cmidrule(lr){6-7}\cmidrule(l){8-9}
Forecaster & MAPE & CRPS & Native & Conformal & Width & IS & MAPE & IS \\
\midrule
\multicolumn{9}{@{}l}{\emph{DGP1: deceleration, covariates without signal}} \\
\quad Anchored GP & 5.44 & 4.03 & 78.4 & 90.0 & 31.1 & 38.2 & 90 & 56 \\
\quad Unanchored GP & 6.44 & 4.64 & 69.5 & 89.0 & 34.0 & 42.6 & 65 & 48 \\
\quad AR(1), no covariates & 5.79 & 4.01 & 88.1 & 86.9 & 25.3 & 33.6 & 71 & 65 \\
\quad ARIMA(1,1,1) & 5.47 & 3.87 & 86.9 & 88.4 & 25.0 & 32.3 & 79 & 72 \\
\quad Theta & \textbf{5.13} & \textbf{3.67} & 88.9 & 88.5 & 23.8 & \textbf{29.5} & 89 & 88 \\
\quad Random walk & 7.03 & 5.32 & 98.9 & 88.9 & 30.0 & 37.3 & -- & -- \\
\addlinespace
\multicolumn{9}{@{}l}{\emph{DGP2: deceleration, two covariates with signal}} \\
\quad Anchored GP & \textbf{6.61} & \textbf{4.93} & 76.6 & 88.5 & 34.2 & \textbf{43.0} & 90 & 67 \\
\quad Unanchored GP & 7.40 & 5.28 & 73.0 & 88.0 & 35.7 & 45.3 & 72 & 61 \\
\quad AR(1), no covariates & 8.05 & 5.56 & 88.1 & 87.9 & 35.0 & 46.3 & 66 & 61 \\
\quad ARIMA(1,1,1) & 7.85 & 5.61 & 83.2 & 86.6 & 35.5 & 47.5 & 67 & 63 \\
\quad Theta & 8.51 & 6.06 & 82.1 & 88.8 & 37.2 & 47.3 & 66 & 78 \\
\quad Random walk & 9.01 & 6.82 & 94.8 & 87.1 & 39.6 & 52.9 & -- & -- \\
\addlinespace
\multicolumn{9}{@{}l}{\emph{DGP3: deceleration and a level shift}} \\
\quad Anchored GP & 7.99 & 6.78 & 78.1 & 87.5 & 115.8 & 181.5 & 71 & 34 \\
\quad Unanchored GP & 9.86 & 7.77 & 63.8 & 87.5 & 105.9 & 158.9 & 38 & 63 \\
\quad AR(1), no covariates & 9.20 & 6.99 & 81.9 & 87.4 & 98.2 & \textbf{156.4} & 43 & 59 \\
\quad ARIMA(1,1,1) & 9.19 & 7.23 & 77.4 & 87.2 & 98.0 & 162.4 & 42 & 55 \\
\quad Theta & \textbf{7.26} & \textbf{6.16} & 85.9 & 87.5 & 101.1 & 167.3 & 89 & 33 \\
\quad Random walk & 8.99 & 7.75 & 87.5 & 87.5 & 88.2 & 160.0 & -- & -- \\
\bottomrule
\end{tabular}}
\tabnote{Note: MAPE and CRPS are computed over the twelve forecasts of each replication; coverage, width
(log points) and interval score (IS) over the eight forecasts with conformal intervals. Native
coverage is that of the forecaster's own Gaussian interval. ``Beats RW'' is the percentage of replications
in which the forecaster has a lower MAPE or IS than the random walk. Monte Carlo standard errors are at
most $0.21$ for MAPE and $1.95$ for IS in DGP1 and DGP2 ($6.77$ in DGP3). Bold marks the best value in each
block.}
\label{tab:sim}
\end{table}

\subsection{Results}\label{sec:sim_results}

Point accuracy depends on whether the covariates carry signal, and the anchoring decides how much the GP
loses when they do not. Under deceleration alone (DGP1) theta is the most accurate forecaster (MAPE
$5.13\%$). The anchored GP ($5.44\%$) is within $0.31$ points of it and level with ARIMA ($5.47\%$),
whereas the unanchored GP ($6.44\%$) is less accurate than its own parametric mean, the AR(1)
($5.79\%$); the random walk ($7.03\%$), whose zero drift under-predicts growth that stays positive
throughout, is last. When two covariates carry signal (DGP2) both GPs overtake the univariate methods, and
the anchored GP is the most accurate forecaster ($6.61\%$, against $7.40\%$ for the unanchored GP, $7.85\%$
for ARIMA, $8.51\%$ for theta and $9.01\%$ for the random walk), ahead of theta in 87 of the 100
replications. The anchored and unanchored GPs select on average $1.13$ and $1.08$ of the two signal
covariates at each origin.
With a level shift (DGP3) theta is again the most accurate ($7.26\%$), followed by the anchored GP
($7.99\%$) and the random walk ($8.99\%$), while the autoregressions of the AR(1), ARIMA and the unanchored
GP ($9.86\%$) carry the shift into the forecasts of the following years.

The kernel matters less than the signal (Table~\ref{tab:kernelchoice} in Appendix~\ref{app:agp}). With the
other kernels of Section~\ref{sec:helps}, the isotropic stationary kernels give the anchored GP MAPEs within
$0.06$ points of one another in DGP2; ARD, whose length-scales are point estimates here, loses $0.20$ and
$0.27$ points; and a linear kernel loses between $0.64$ and $0.71$ points when the covariates carry no
signal (DGP1 and DGP3). Without the GP, keeping only the anchor and the persistence term, the MAPE is
$0.88$ points higher in DGP2 and $0.37$ and $0.48$ points lower in DGP1 and DGP3.

The native intervals show the same ordering of the two GPs. The unanchored GP's nominal $90\%$ intervals
cover $69.5\%$, $73.0\%$ and $63.8\%$ of outcomes in DGP1 to DGP3, the anchored GP's $78.4\%$, $76.6\%$ and
$78.1\%$, even in posterior-mode form; the random walk's cover $98.9\%$ in DGP1. Conformal calibration
brings every forecaster to between $86.6\%$ and $90.0\%$ in DGP1 and DGP2, but not at the same width.
Without covariate signal the univariate methods have the sharpest calibrated intervals (interval score
$29.5$ for theta, against $38.2$ for the anchored GP and $42.6$ for the unanchored GP); with signal the
anchored GP has the lowest interval score ($43.0$, against $45.3$ for the unanchored GP and $47.3$ for
theta). A single level shift changes the comparison altogether. Every forecaster misses it, and the
running-maximum quantile carries the miss into every later interval, which becomes three to four times as
wide (between $88$ and $116$ log points). The interval scores of all six forecasters rise to between
$156$ and $182$.

The simulation therefore supports the design of the anchored GP. Anchoring makes the GP fail gracefully:
when the covariates are uninformative it stays close to the benchmark it is anchored on, rather than
falling more than a point behind it as the unanchored GP does, and when they carry signal it turns that
signal into the most accurate forecasts of any method considered. It also suggests what to expect from the application: on data in which the
covariates carry little stable signal, the anchored GP should come close to theta, not beat it. Finally,
one break in the calibration window can dominate an interval comparison on its own, which is one reason
for the pooled layer of Section~\ref{sec:conformal}.

\section{Real data analysis: Shanghai fiscal revenue}\label{sec:data_analysis}

\subsection{Data}\label{sec:data}

\paragraph{Revenues} The data are annual figures for Shanghai, 1994--2024 ($n=31$), from the Shanghai
Statistical Yearbook and the National Bureau of Statistics of China (Appendix~\ref{app:data}). We
forecast seven revenue series (Table~\ref{tab:revenues}): total tax revenue, general public budget
revenue, value-added tax plus business tax (VAT$+$BT), personal income tax (PIT), corporate income tax
(CIT), domestic excise and customs taxation. Total tax revenue exceeds general public budget revenue
because it counts taxes collected in Shanghai, including those assigned to the central government,
whereas budget revenue is the municipality's own budget and includes non-tax items. Two series are
reconstructed to be continuous across reforms. Business tax was abolished in favor of VAT, a reform
Shanghai piloted from 2012 and completed nationally on 1 May 2016, so we model the sum VAT$+$BT. The 2008
unification of domestic and foreign corporate income tax is bridged by including foreign-enterprise
income tax in CIT. The merged VAT$+$BT series falls by $14\%$ in 2016 and rises by $47\%$ in 2017,
consistent with business tax collected before the reform's completion not being recorded in the 2016
figure. Stamp tax on securities transactions is excluded, since its driver, equity-market turnover, is
not among the covariates and its growth is extremely volatile.

\begin{table}[tbp]
\tbl{The seven revenue series: levels and annual log growth before and after the first forecast
origin.}
{\begin{tabular}{@{}lrrrrrr@{}}
\toprule
 & \multicolumn{2}{c}{Level (100 million yuan)} & \multicolumn{2}{c}{Mean growth (\%)} & \multicolumn{2}{c}{SD of growth (\%)} \\
\cmidrule(lr){2-3}\cmidrule(lr){4-5}\cmidrule(l){6-7}
Revenue & 1994 & 2024 & 1995--2012 & 2013--2024 & 1995--2012 & 2013--2024 \\
\midrule
Total tax revenue & 504 & 18,548 & 16.8 & 4.8 & 10.2 & 6.9 \\
General public budget revenue & 176 & 8,374 & 17.0 & 6.7 & 6.6 & 6.0 \\
VAT $+$ business tax & 257 & 5,208 & 13.7 & 4.6 & 5.0 & 17.0 \\
Personal income tax & 8 & 2,409 & 25.8 & 9.2 & 14.1 & 12.8 \\
Corporate income tax & 76 & 4,185 & 18.5 & 5.7 & 13.5 & 10.0 \\
Domestic excise & 29 & 896 & 17.1 & 2.9 & 12.2 & 12.4 \\
Customs taxation & 76 & 3,332 & 20.2 & 1.2 & 16.6 & 8.8 \\
\bottomrule
\end{tabular}}
\label{tab:revenues}
\end{table}

\paragraph{Covariates} The candidate covariates are 153 annual indicators of output, prices,
investment, trade, finance, household income and consumption, and social conditions. Three early-sample
gaps are interpolated, and eleven indicators with missing recent values are dropped after a redundancy
check, so no value in the forecast period is imputed. Covariates enter the models as annual first differences,
dated one year before the forecast year, and are standardized within each training window. In levels the
pool is strongly collinear (mean absolute pairwise correlation $0.58$, first principal component $63\%$ of
variance); differencing removes most of the common trend (mean absolute correlation $0.19$, first
component $18\%$) but leaves a large pool of weak, noisy proxies for one business cycle.

\begin{figure}[tbp]
\centering
\includegraphics[width=\textwidth]{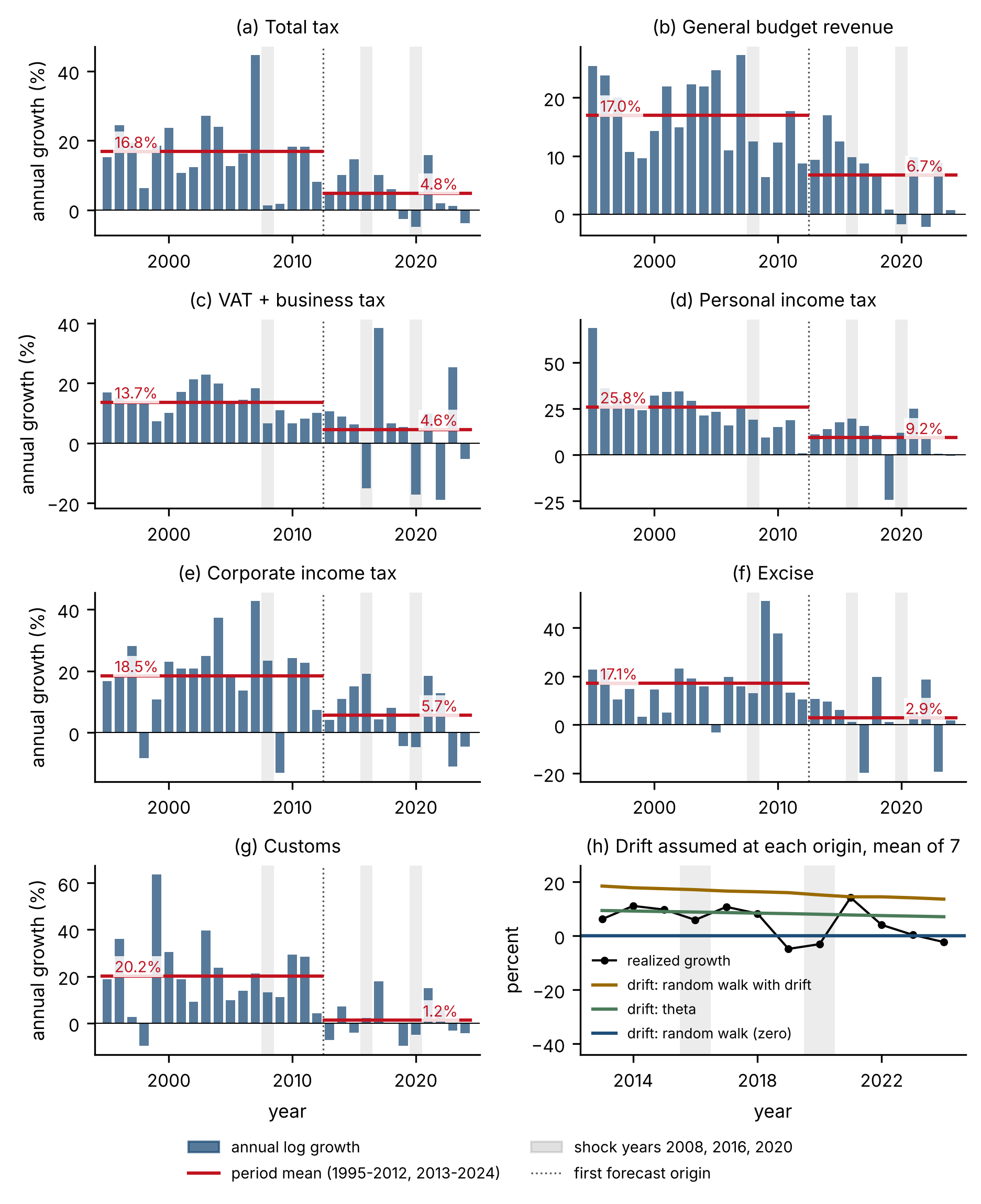}
\caption{Annual log growth of the seven revenues, with period means for 1995--2012 and 2013--2024 (red).
Panel (h) averages over the revenues, at each forecast origin, the drift each benchmark extrapolates and
the growth that was realized: the random walk with drift carries the high growth of the early sample
forward, the random walk assumes none, and the theta method, the anchor of the anchored GP, sits between
them.}
\label{fig:growth}
\end{figure}

\paragraph{Deceleration and shocks} Figure~\ref{fig:growth} shows the feature of the data that matters
most for forecasting: mean growth fell from $13.7$--$25.8\%$ a year over 1995--2012 to $1.2$--$9.2\%$ over
2013--2024, while the volatility of VAT$+$BT growth more than tripled. A forecaster that extrapolates
historical drift will over-predict throughout the test period, and one that assumes no drift will
under-predict while growth remains positive. We treat 2008 (global financial crisis), 2016 (completion of
the VAT reform and the change in central--local VAT sharing, from 75:25 to 50:50) and 2020 (COVID-19) as
shock years. Two further policy changes fall in the evaluation years and are not treated as shocks. The
personal income tax reform of 2018--2019 was followed by a fall of $22\%$ in PIT revenue in 2019, and
large refunds of VAT credits in 2022, the year of Shanghai's spring lockdown, by a fall of $17\%$ in
VAT$+$BT and a recovery of $29\%$ in 2023. Both are kept in the evaluation; the 2019 fall in PIT is among
the three largest errors of ten of the twelve forecasters. Adding indicators for 2019 and 2022 barely
changes the unanchored GP's accuracy (Table~\ref{tab:spec} in Appendix~\ref{app:gp}).

\subsection{Development period}\label{sec:dev}

Table~\ref{tab:dev} reports the development period, 2005--2012, a regime of high growth. The theta anchor is far ahead of the random-walk anchor (MAPE $9.49\%$ against $14.46\%$ with
selected covariates), and selected covariates are ahead of targeted factors ($9.49\%$ against $10.12\%$),
so the protocol kept the theta anchor and selection. Among the estimation methods, the No-U-Turn sampler
with Student-$t$ noise gives the lowest CRPS ($7.72$, against $8.39$ for the posterior mode) and raises
native coverage from $65\%$ to $73\%$, and it was chosen. Equal weights gave the lowest development interval
score of the pooled conformal layer ($\rho=1$). In this period the anchored GP ($9.12\%$) is ahead of the
unanchored GP ($10.20\%$), the random walk with drift ($10.20\%$) and the random walk ($15.15\%$), and
behind theta ($8.94\%$).

\begin{table}[tbp]
\tbl{Development period: one-step-ahead accuracy for target years 2005--2012, excluding 2008 (49
revenue-years).}
{\setlength{\tabcolsep}{4pt}\begin{tabular}{@{}lrrrr@{}}
\toprule
Forecaster & MAPE & MdAPE & CRPS & Native cov.\ (\%) \\
\midrule
\multicolumn{5}{@{}l}{\emph{Anchored GP candidates}} \\
\quad 1. Theta anchor, selected covariates, MAP & 9.49 & 8.18 & 8.39 & 65.3 \\
\quad 2. Theta anchor, two targeted factors, MAP & 10.12 & 7.40 & 8.78 & 63.3 \\
\quad 3. Random-walk anchor, selected covariates, MAP & 14.46 & 13.44 & 13.25 & 36.7 \\
\quad 4. Random-walk anchor, two targeted factors, MAP & 16.23 & 14.96 & 14.96 & 32.7 \\
\addlinespace
\quad 5. Theta anchor, selected covariates, MAP pooled across revenues & 9.02 & 6.82 & 7.74 & 61.2 \\
\quad 6. Theta anchor, selected covariates, NUTS, Gaussian noise & 9.11 & 5.94 & 7.74 & 71.4 \\
\quad \textbf{7. Theta anchor, selected covariates, NUTS, Student-$t$ noise} & \textbf{9.12} & \textbf{6.11} & \textbf{7.72} & \textbf{73.5} \\
\addlinespace
\quad 8. As row 1, uncentered deviations$^{a}$ & 9.48 & 6.76 & 7.86 & 61.2 \\
\quad 9. As row 2, uncentered deviations$^{a}$ & 9.90 & 7.78 & 8.13 & 63.3 \\
\multicolumn{5}{@{}l}{\emph{Benchmarks}} \\
\quad Theta & 8.94 & 7.04 & 7.40 & 79.6 \\
\quad Random walk & 15.15 & 13.92 & 11.55 & 91.8 \\
\quad Random walk with drift & 10.20 & 8.40 & 7.33 & 83.7 \\
\quad Unanchored GP & 10.20 & 7.21 & 8.16 & 61.2 \\
\bottomrule
\end{tabular}}
\tabnote{Note: Candidates 1--4 decide the anchor and the inputs (lowest MAPE), candidates 1 and 5--7 the
estimation (lowest CRPS); the frozen specification is in bold. $^{a}$Not eligible for selection; reported
to show the effect of carrying the window-mean deviation into the forecast. MAP is the posterior mode and
NUTS the No-U-Turn sampler; MdAPE is the median absolute percentage error.}
\label{tab:dev}
\end{table}

\subsection{Point accuracy}\label{sec:point}

\begin{figure}[tbp]
\centering
\includegraphics[width=\textwidth]{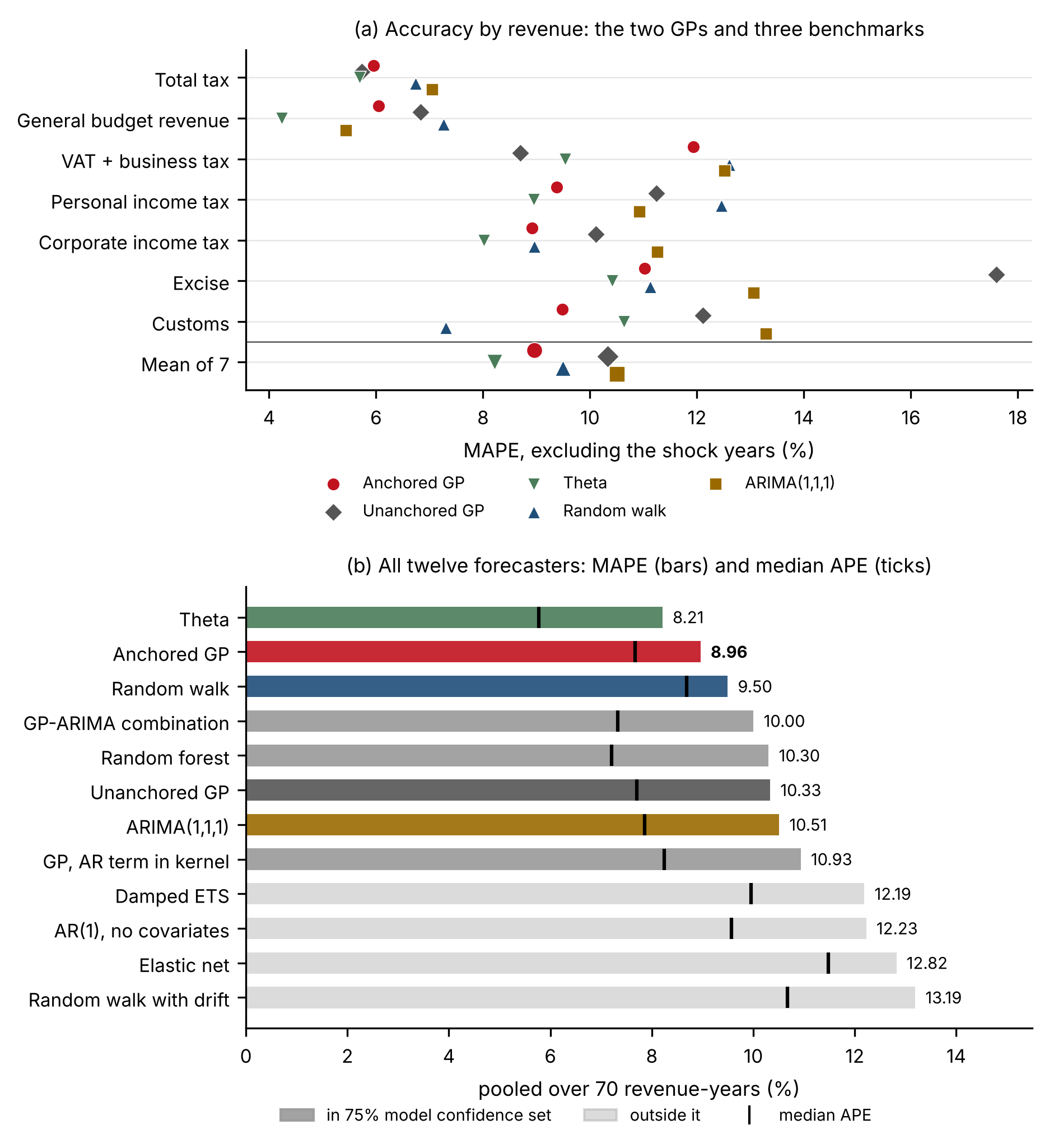}
\caption{Point accuracy on the test period. (a) MAPE by revenue for the two GPs and three benchmarks. (b)
Pooled MAPE (bars) and median absolute percentage error (ticks) for all twelve forecasters; bars are
shaded by membership of the $75\%$ model confidence set for absolute percentage error.}
\label{fig:point}
\end{figure}

Table~\ref{tab:point} and Figure~\ref{fig:point} report the test-period point forecasts. The theta method
is the most accurate forecaster on the mean ($8.21\%$) and on the median ($5.78\%$). The anchored GP is
second on the mean ($8.96\%$), ahead of the random walk ($9.50\%$), the GP--ARIMA combination
($10.00\%$), the random forest ($10.30\%$), the unanchored GP ($10.33\%$) and ARIMA ($10.51\%$); the GP
with the autoregression in its kernel, damped exponential smoothing, the AR(1), the elastic net and the
random walk with drift are less accurate still. Including the two shock years, the anchored GP's MAPE is
$9.18\%$, against $8.61\%$ for theta, $9.28\%$ for the random walk and $11.46\%$ for the unanchored GP.

\begin{table}[tbp]
\tbl{One-step-ahead MAPE (\%) by revenue on the test period, excluding the shock years 2016 and 2020.}
{\setlength{\tabcolsep}{3.4pt}\begin{tabular}{@{}lrrrrrrrrr@{}}
\toprule
Forecaster & Total tax & Gen.\ budget & VAT$+$BT & PIT & CIT & Excise & Customs & Mean & MdAPE \\
\midrule
Anchored GP & 5.95 & 6.05 & 11.93 & 9.38 & 8.91 & 11.02 & 9.48 & 8.96 & 7.67 \\
\addlinespace
Unanchored GP & 5.73 & 6.84 & \textbf{8.70} & 11.24 & 10.11 & 17.60 & 12.11 & 10.33 & 7.71 \\
GP, AR term in kernel & 5.76 & 6.03 & 13.41 & 12.57 & 10.93 & 15.37 & 12.47 & 10.93 & 8.25 \\
Elastic net & 6.38 & 6.46 & 12.81 & 20.10 & 11.63 & 17.90 & 14.47 & 12.82 & 11.48 \\
Random forest & 7.37 & 5.63 & 10.99 & 11.35 & 9.27 & 14.29 & 13.22 & 10.30 & 7.20 \\
\addlinespace
GP--ARIMA combination & 5.98 & 6.01 & 10.59 & 10.29 & 10.22 & 14.81 & 12.13 & 10.00 & 7.33 \\
\addlinespace
AR(1), no covariates & 9.63 & 7.09 & 13.19 & 10.36 & 12.96 & 14.84 & 17.51 & 12.23 & 9.57 \\
ARIMA(1,1,1) & 7.06 & 5.44 & 12.52 & 10.93 & 11.26 & 13.06 & 13.30 & 10.51 & 7.86 \\
Damped ETS & 12.62 & 8.14 & 11.03 & 11.47 & 9.97 & 12.03 & 20.05 & 12.19 & 9.95 \\
Theta & \textbf{5.69} & \textbf{4.24} & 9.54 & \textbf{8.95} & \textbf{8.01} & \textbf{10.41} & 10.63 & \textbf{8.21} & \textbf{5.78} \\
Random walk & 6.74 & 7.27 & 12.61 & 12.45 & 8.96 & 11.13 & \textbf{7.31} & 9.50 & 8.69 \\
Random walk with drift & 9.93 & 8.55 & 12.02 & 17.84 & 12.63 & 14.89 & 16.48 & 13.19 & 10.68 \\
\bottomrule
\end{tabular}}
\tabnote{Note: Ten forecasts per revenue. MdAPE is the median absolute percentage error over all 70
forecasts. Bold marks the most accurate forecaster in each column.}
\label{tab:point}
\end{table}

The tests (Table~\ref{tab:testsagp}) say how much of this ordering the data can support. The anchored GP
improves on the unanchored GP by $1.37$ points ($p=0.086$ pooled, on five of seven revenues). Its
gains over ARIMA ($p=0.032$), the GP with the autoregression in its kernel ($p=0.010$), damped exponential
smoothing ($p=0.008$), the AR(1) ($p=0.002$), the elastic net and the random walk with drift (both
$p<0.001$) are significant when revenue-years are pooled. On year averages, those over the elastic net,
damped exponential smoothing and the random walk with drift remain significant. It is ahead of the random walk
on six of the seven revenues, by $0.53$ points on average ($p=0.45$). Against theta the difference is
$0.75$ points ($p=0.20$ pooled, $p=0.44$ on year averages), so the two cannot be distinguished, although
theta is ahead on six revenues. Neither the anchored GP nor any of the other eight candidates of the
protocol beats theta in Hansen's test for superior predictive ability ($p=0.84$), and the model confidence
set retains the anchored GP at every conventional level ($p=0.64$).

\begin{table}[tbp]
\tbl{Diebold--Mariano tests of the anchored GP against every other forecaster, with the
Harvey--Leybourne--Newbold correction.}
{\setlength{\tabcolsep}{2.6pt}\begin{tabular}{@{}lrrrrrrrrrc@{}}
\toprule
 & \multicolumn{3}{c}{APE (70)} & \multicolumn{3}{c}{CRPS (70)} & \multicolumn{3}{c}{Interval score (49)} & \\
\cmidrule(lr){2-4}\cmidrule(lr){5-7}\cmidrule(lr){8-10}
Anchored GP & $\bar\delta$ & $p$ & $p_{\text{yr}}$ & $\bar\delta$ & $p$ & $p_{\text{yr}}$ & $\bar\delta$ & $p$ & $p_{\text{yr}}$ & Rev.\ won \\
\midrule
vs Theta & $+0.75$ & 0.204 & 0.439 & $+0.68$ & 0.095 & 0.225 & $+1.1$ & 0.887 & 0.840 & 1/7 \\
vs Random walk & $-0.53$ & 0.446 & 0.652 & $-0.88$ & 0.057 & 0.093 & $+10.4$ & 0.156 & 0.113 & 6/7 \\
vs Unanchored GP & $-1.37$ & 0.086 & 0.268 & $-0.99$ & 0.061 & 0.222 & $-13.3$ & 0.003 & 0.009 & 5/7 \\
vs GP, AR term in kernel & $-1.97$ & 0.010 & 0.121 & $-1.26$ & 0.018 & 0.132 & $-3.7$ & 0.580 & 0.266 & 5/7 \\
vs Elastic net & $-3.86$ & $<$0.001 & 0.022 & $-3.58$ & $<$0.001 & 0.010 & $-16.4$ & 0.149 & 0.171 & 7/7 \\
vs Random forest & $-1.34$ & 0.072 & 0.205 & $-0.43$ & 0.386 & 0.517 & $-2.0$ & 0.798 & 0.669 & 5/7 \\
vs GP--ARIMA comb. & $-1.04$ & 0.096 & 0.258 & $-0.43$ & 0.254 & 0.435 & $-8.7$ & $<$0.001 & 0.003 & 5/7 \\
vs ARIMA(1,1,1) & $-1.55$ & 0.032 & 0.181 & $-0.76$ & 0.074 & 0.235 & $-7.6$ & 0.002 & 0.003 & 6/7 \\
vs Damped ETS & $-3.23$ & 0.008 & 0.037 & $-1.43$ & 0.130 & 0.136 & $+4.6$ & 0.722 & 0.655 & 6/7 \\
vs Random walk with drift & $-4.23$ & $<$0.001 & 0.047 & $-1.87$ & 0.012 & 0.119 & $-5.2$ & 0.683 & 0.653 & 7/7 \\
vs AR(1), no covariates & $-3.27$ & 0.002 & 0.058 & $-1.62$ & 0.007 & 0.097 & $-17.3$ & 0.001 & 0.001 & 7/7 \\
\bottomrule
\end{tabular}}
\tabnote{Note: $\bar\delta$ is the mean loss of the anchored GP minus that of the other forecaster (negative
favors the anchored GP); $p$ pools all revenue-years, $p_{\text{yr}}$ uses the cross-revenue average in
each year. The interval score refers to the pooled conformal layer. ``Rev.\ won'' counts the revenues on
which the anchored GP has the lower MAPE.}
\label{tab:testsagp}
\end{table}

\subsection{Probabilistic accuracy and calibrated intervals}\label{sec:intervals}

Table~\ref{tab:prob} turns to distributions and intervals. On CRPS the anchored GP ($6.58$) is second only
to theta ($5.90$; $p=0.10$), ahead of the random walk ($7.47$; $p=0.057$ pooled, $p=0.093$ on year
averages) and of the unanchored GP ($7.57$; $p=0.061$). Its native $90\%$ intervals cover $81\%$ of
outcomes, against $66\%$ for the unanchored GP, so priors, posterior averaging and Student-$t$ noise remove
much of the overconfidence; the elastic net's intervals cover $44\%$, and the random walk's $97\%$, the last
because the dispersion of past growth is dominated by the high-growth early years.

\begin{table}[tbp]
\tbl{Probabilistic and interval accuracy on the test period.}
{\setlength{\tabcolsep}{2.4pt}\begin{tabular}{@{}lrrrrrrrcrr@{}}
\toprule
 & \multicolumn{2}{c}{Native} & \multicolumn{2}{c}{Per-series layer} & \multicolumn{4}{c}{Pooled layer} & \multicolumn{2}{c}{MCS $p$} \\
\cmidrule(lr){2-3}\cmidrule(lr){4-5}\cmidrule(lr){6-9}\cmidrule(l){10-11}
Forecaster & CRPS & Cov. & Cov. & IS & Covered & Width & IS & $p$ vs RW & IS & APE \\
\midrule
Anchored GP & 6.58 & 81.4 & 87.8 & 86.7 & 43/49 & 39.4 & 64.4 & 0.156 / 0.113 & 0.584 & 0.642 \\
\addlinespace
Unanchored GP & 7.57 & 65.7 & 91.8 & 109.7 & 42/49 & 51.6 & 77.6 & 0.003 / 0.013 & 0.156 & 0.477 \\
GP, AR term in kernel & 7.84 & 65.7 & 87.8 & 100.0 & 43/49 & 51.1 & 68.0 & 0.018 / 0.014 & 0.502 & 0.395 \\
Elastic net & 10.17 & 44.3 & 85.7 & 105.7 & 43/49 & 49.5 & 80.8 & 0.029 / 0.047 & 0.332 & 0.096 \\
Random forest & 7.01 & 84.3 & 89.8 & 82.8 & 45/49 & 43.3 & 66.4 & 0.184 / 0.067 & 0.553 & 0.477 \\
\addlinespace
GP--ARIMA combination & 7.01 & 87.1 & 87.8 & 94.2 & 44/49 & 49.2 & 73.1 & 0.008 / 0.016 & 0.332 & 0.477 \\
\addlinespace
AR(1), no covariates & 8.20 & 90.0 & 73.5 & 98.2 & 42/49 & 54.8 & 81.6 & $<$0.001 / 0.002 & $<$0.001 & 0.124 \\
ARIMA(1,1,1) & 7.34 & 88.6 & 83.7 & 90.2 & 43/49 & 49.7 & 71.9 & 0.012 / 0.020 & 0.332 & 0.477 \\
Damped ETS & 8.01 & 78.6 & 85.7 & 73.6 & 48/49 & 58.9 & 59.7 & 0.499 / 0.385 & 0.584 & 0.124 \\
Theta & \textbf{5.90} & 91.4 & 89.8 & 70.9 & 41/49 & 39.3 & 63.3 & 0.267 / 0.114 & 0.584 & 1.000 \\
Random walk & 7.47 & 97.1 & 83.7 & 63.2 & 42/49 & 38.8 & \textbf{53.9} & -- & 1.000 & 0.642 \\
Random walk with drift & 8.46 & 87.1 & 83.7 & 91.3 & 45/49 & 54.4 & 69.5 & 0.180 / 0.135 & 0.553 & 0.096 \\
\bottomrule
\end{tabular}}
\tabnote{Note: CRPS and native coverage (Cov., \%) use the 70 forecasts that exclude the shock years; conformal intervals use
the 49 forecasts after burn-in (seven per revenue). Per-series layer: normalized scores of the same
revenue, equation \eqref{eq:conf}. Pooled layer: absolute log errors of all seven revenues. Width and
interval score (IS) are in log points; ``$p$ vs RW'' is the Diebold--Mariano $p$-value for the
pooled-layer interval-score difference with the random walk (pooled / year-averaged). MCS columns give
model confidence set $p$-values for the pooled-layer interval score and for the absolute percentage
error.}
\label{tab:prob}
\end{table}

\begin{figure}[tbp]
\centering
\includegraphics[width=\textwidth]{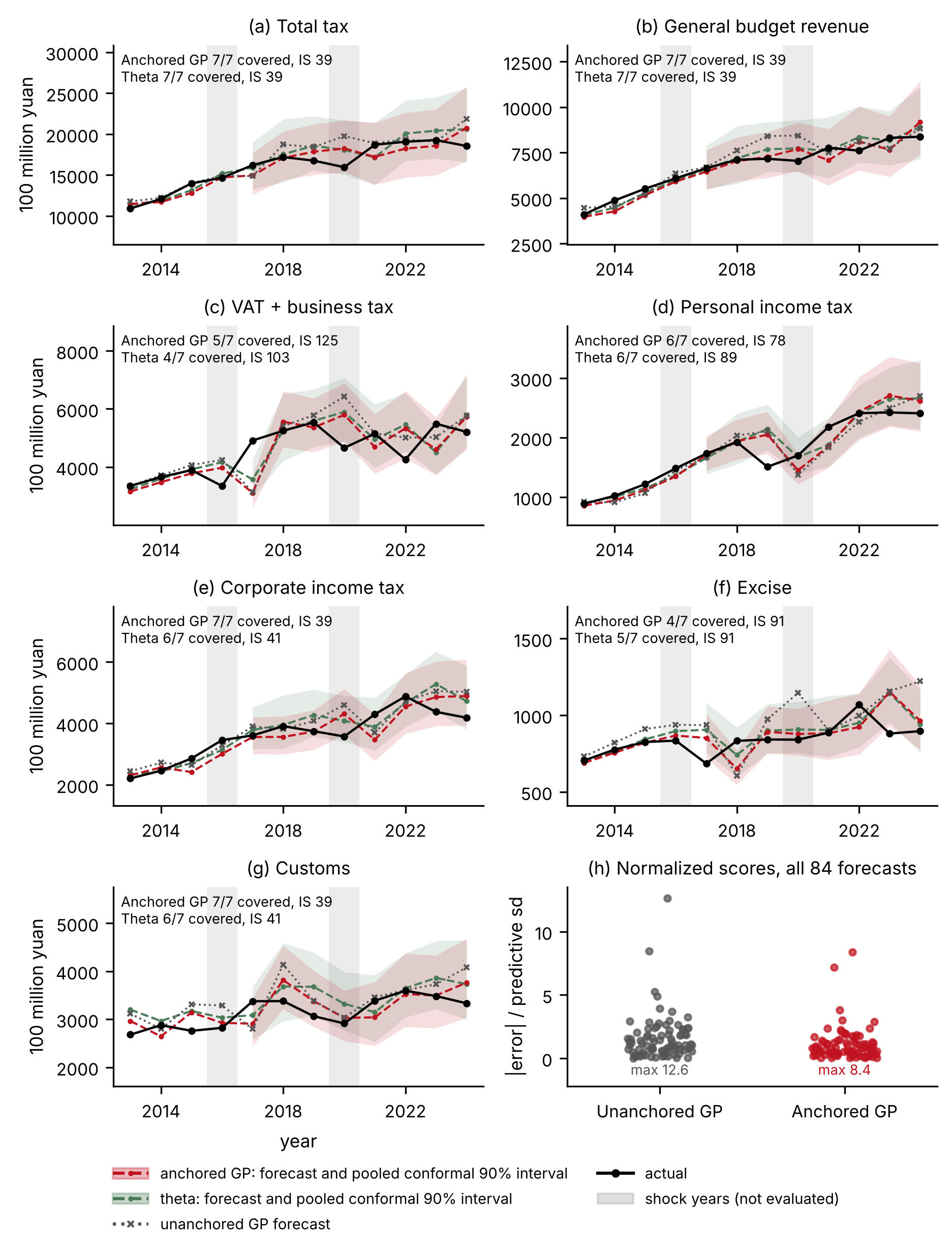}
\caption{One-step-ahead forecasts of the anchored GP (red) and theta (green) with their pooled conformal
$90\%$ intervals, the unanchored GP's forecasts (gray crosses) and actual revenue (black); gray bands mark
the shock years, which are not evaluated. Panel text gives coverage over the seven evaluation years and
the mean interval score. (h) Normalized scores $|y_t-\hat y_t|/\hat\sigma_t$ of all 84 forecasts of the
two GPs.}
\label{fig:fan}
\end{figure}

Calibration shows how much the choice of conformal layer matters. Under the per-series layer, which
carries forward the largest past normalized miss, the unanchored GP's intervals are among the widest
($80.6$ log points, against $40.7$ for the random walk) and its interval score is the worst of the twelve
($109.7$, against $63.2$ for the random walk). The mechanism is visible in Figure~\ref{fig:fan}: the
unanchored GP's predictive standard deviation is small (on average $8.1$ log points) and does not track
its errors (within-revenue rank correlation $0.06$), so one reform-year miss --- VAT$+$BT in 2017, when
the series rebounded by $47\%$ --- yields a normalized score of $12.6$ that multiplies every later
VAT$+$BT interval. The anchored GP's predictive standard deviation is larger ($10.4$ on average) and
tracks its errors somewhat better (rank correlation $0.13$); its normalized score for the same miss is
$8.4$, and under the same layer its interval score falls to $86.7$.

\begin{figure}[tbp]
\centering
\includegraphics[width=\textwidth]{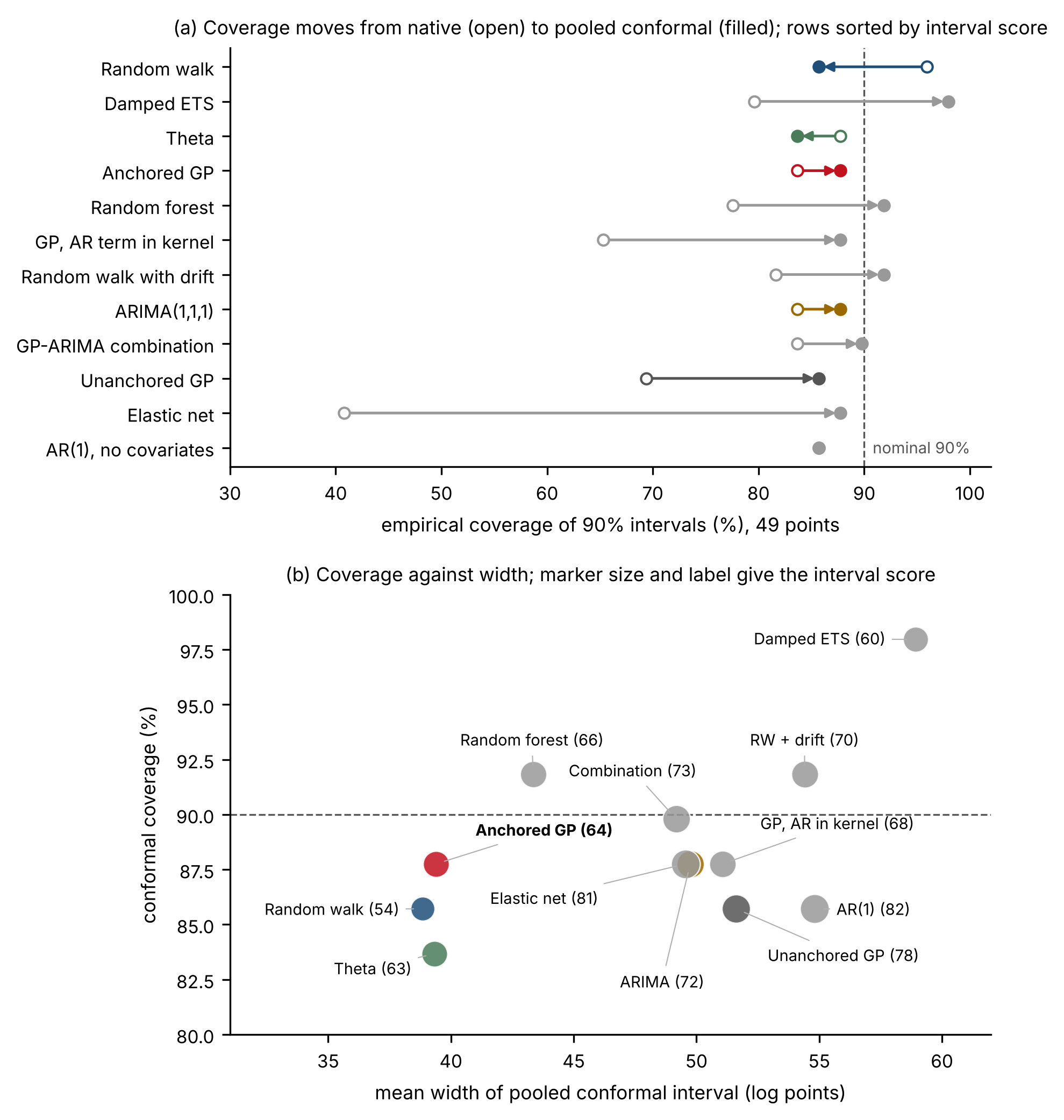}
\caption{Calibration and sharpness of the $90\%$ intervals on the 49 conformal evaluation points, pooled
layer. (a) Coverage of the native interval (open) and of the conformal interval (filled), sorted by
conformal interval score; where the two coincide only the filled marker is visible. (b) Conformal coverage
against mean width; marker size and the label in parentheses give the interval score. RW is the random
walk and Combination the GP--ARIMA combination.}
\label{fig:sharp}
\end{figure}

The pooled layer removes the running
maximum for every forecaster. Under it the anchored GP covers $43$ of $49$ outcomes ($88\%$) with
intervals $39.4$ log points wide, nearly a quarter narrower than the unanchored GP's ($51.6$), and its interval score ($64.4$) is level with
theta's ($63.3$; $p=0.89$) and significantly lower than the unanchored GP's ($77.6$; $p=0.003$). The random
walk's remains the lowest ($53.9$; $p=0.16$ against the anchored GP), and damped exponential smoothing,
whose intervals are wide but rarely miss, is second ($59.7$). Figure~\ref{fig:sharp} shows the trade-off.

The ordering is robust to how the layers are built (Table~\ref{tab:robust} in Appendix~\ref{app:agp}): across eight variants --- normalized or
absolute scores, shock years in or out of the calibration set, and VAT$+$BT in 2017 treated as a shock
year, under either layer --- the random walk has the lowest interval score of the nine forecasters
compared, and the anchored GP improves on the unanchored GP in every variant.

\subsection{What the anchor, the covariates and the kernel contribute}\label{sec:helps}

\paragraph{The anchor and the error model} The gain over the unanchored GP comes from the anchor and from
the error model. Measured in log points,
the unanchored GP over-forecasts by $3.53$ on average over the test period and its errors have a standard
deviation of $13.15$; its parametric mean alone, the AR(1), over-forecasts by $7.92$. The anchored GP's
mean error is $+0.91$ (a slight under-forecast) and its standard deviation $12.12$. The candidates of the
protocol separate the contributions (Table~\ref{tab:variants}). With the posterior mode as estimator, anchoring on theta
lowers the MAPE from the unanchored GP's $10.33\%$ to $9.24\%$, whereas anchoring on the random walk raises
it to $11.78\%$; carrying the window-mean deviation into the forecast, as the uncentered variant does,
gives back most of the gain ($10.08\%$), because it re-introduces the drift of the training years. Every
theta-anchored candidate is more accurate than the unanchored GP, with test MAPEs between $8.83\%$ and
$10.08\%$. Fully Bayesian estimation then adds accuracy and calibration: $8.96\%$ with Student-$t$ noise and
$8.83\%$ with Gaussian noise, with native coverage of $81\%$ and $80\%$ against $67\%$ for the posterior
mode.

\paragraph{The covariate corrections} The covariate-driven corrections to the anchor are informative on
average but not year by year. The
anchored GP's forecasts lie on average $3.41$ log points below theta's, and theta over-forecasts by $2.50$
points on average in the test period, so the corrections remove theta's bias and slightly overshoot it.
Their year-to-year variation, however, does not track theta's errors (correlation $-0.09$, $p=0.48$): the
anchored GP's errors are less biased than theta's but more dispersed (standard deviation $12.12$ against
$10.85$), and it has the smaller absolute error in $39\%$ of revenue-years. This is the pattern the
simulation produces when the covariates carry little stable signal (DGP1), and it is consistent with the
instability of the selected covariates across origins (Section~\ref{sec:selection}). The covariate term
carries most of the correction, $-2.7$ of the $-3.4$ points, and persistence the rest ($-0.7$).
Section~\ref{sec:vat} examines the one revenue on which the correction does harm.

\paragraph{The unanchored GP} The unanchored GP's results remain informative about what the covariates can
do. Its covariate channel improves on the same autoregression without covariates ($10.33\%$ against
$12.23\%$; $p=0.06$, Wilcoxon $p=0.025$), and placing the autoregression in the mean function beats placing
it in the kernel ($10.33\%$ against $10.93\%$). Kernel choice barely matters: across seven kernels --- Mat\'ern with smoothness
$1/2$, $3/2$ and $5/2$, squared exponential and rational quadratic, isotropic and with automatic relevance
determination --- the mean MAPE ranges from $10.12\%$ to $10.34\%$, and adding a linear kernel to the
Mat\'ern-$3/2$ raises it to $11.52\%$ (Table~\ref{tab:kernels} and Figure~\ref{fig:kernels} in
Appendix~\ref{app:gp}). Replacing the selected covariates by a fixed, theory-defined set per revenue
raises its MAPE to $11.89\%$, and alternative sets of shock indicators move it by less than $0.06$ points
(Table~\ref{tab:spec}). Its pairwise tests against the benchmarks are in Table~\ref{tab:tests}.

\paragraph{Kernel choice for the anchored GP} The anchored GP is as insensitive to the kernel. Neither
protocol varied the kernel, so after the test run
we refitted the frozen specification with each of the other kernels, changing nothing else
(Table~\ref{tab:kernelchoice} in Appendix~\ref{app:agp}; $p$-values on year averages). The seven
stationary kernels are tied on the development period, with MAPEs between $9.10\%$ and $9.13\%$. On the
test period they range from $8.63\%$ for the Mat\'ern-$1/2$ to $9.19\%$ for the squared exponential,
against $8.96\%$ for the Mat\'ern-$3/2$; only the squared exponential differs significantly from it
($p=0.04$), and the test ordering is unrelated to the development ordering (rank correlation $0.11$).
Smoothness acts as a degree of shrinkage. The smoother the kernel, the larger the correction it applies to
the anchor: on average $2.90$, $3.71$, $3.87$ and $4.12$ log points in absolute value for the
Mat\'ern-$1/2$, $3/2$ and $5/2$ and the squared exponential. The smoother kernels also give narrower
predictive distributions, and a period with little stable covariate signal favored the rougher ones. Separate
length-scales are hardly learned. With the Mat\'ern-$3/2$ ARD kernel the posterior standard deviation of a
log length-scale is $0.70$ on average, against $0.75$ under the prior and $0.53$ for the single
length-scale of the isotropic kernel, and within a fit the largest posterior mean length-scale is typically
only $1.4$ times the smallest. The two ARD kernels shrink the correction slightly and are slightly more
accurate ($8.74\%$ and $8.78\%$; $p>0.1$).

A linear kernel is the exception. A linear function does not return to the anchor away from the data, so
it extrapolates the covariates into the forecast. The average absolute correction nearly doubles, to about
$7$ log points, the test MAPE rises to $9.99\%$ ($9.96\%$ when the linear kernel is added to the Mat\'ern-$3/2$;
$p\le0.04$), and native coverage falls to $70\%$. Without any GP, the anchor and the persistence term
alone give $8.72\%$ on the test period ($p=0.78$) but $9.42\%$ on the development period, and a higher
test interval score ($70.5$ against $64.4$; $p=0.06$). Had the kernel been chosen on the development
period by the rules of the protocol, the MAPE and interval-score criteria would have kept the
Mat\'ern-$3/2$, and the CRPS criterion would have chosen the Mat\'ern-$1/2$, whose development CRPS is
$1.3\%$ lower. For the unanchored GP the kernel matters more for calibration than for accuracy: across the
stationary kernels native coverage ranges from $61\%$ to $77\%$, and the Mat\'ern-$3/2$ with ARD lowers the
interval score from $77.6$ to $71.1$ ($p=0.03$) at unchanged accuracy (panel (b) of
Table~\ref{tab:kernelchoice}).

\subsection{VAT plus business tax}\label{sec:vat}

On VAT$+$BT the unanchored GP is the most accurate of all forecasters ($8.70\%$), and the anchored GP
($11.93\%$) is behind theta ($9.54\%$). The covariates are not the reason: at every origin the two GPs
share three to five of the five covariates they select, and all five in 2013, when they forecast growth of
$10.7$ and $4.7$ log points; growth was $10.5$. Table~\ref{tab:vatmech} in Appendix~\ref{app:vat} decomposes the
anchored GP's correction to the anchor, year by year, into its persistence and covariate parts.

The difference lies in what the correction is measured from. The anchored GP predicts the deviation of
growth from its average deviation over the training window, but adds the prediction to the anchor itself.
Over the 1997--2012 window VAT$+$BT grew $6.08$ points a year faster than the anchor. After 2013 the
correction is negative in eight of the ten evaluation years and $-2.85$ points on average ($-2.18$ from
the covariates, $-0.67$ from persistence), so the slowdown is counted twice: once in the anchor and again
in the correction. Theta over-forecasts each of the other six revenues, by $0.56$ to $6.84$ points a
year, and for five of them the same downward correction reduces the bias. VAT$+$BT is the only revenue
that theta under-forecasts ($2.34$ points a year), and there the correction adds to the under-forecast:
the anchored GP under-forecasts it by $5.19$ points a year, the unanchored GP by $1.34$.

Student-$t$ noise adds the rest of the loss. The largest moves in VAT$+$BT reverse --- log growth of
$-15$ and $+38$ points in 2016 and 2017, $-19$ and $+25$ in 2022 and 2023 --- and the Student-$t$
likelihood treats them as outliers. In the forecast for 2018 its persistence coefficient is $0.18$, which
carries the 2017 rebound forward ($12.4$ log points, against growth of $6.6$), and from 2019 on it lies
between $-0.10$ and $0.08$, so the reversal is not learned. With Gaussian noise the coefficient lies
between $-0.28$ and $-0.12$ from 2018 on, the forecast for 2023 is $14.7$ log points (Student-$t$: $7.9$;
unanchored GP: $16.6$; growth: $25.4$), and the VAT$+$BT MAPE is $10.11\%$. Without VAT$+$BT the anchored
GP's MAPE is $8.47\%$, against $7.99\%$ for theta and $8.98\%$ for the random walk.

\paragraph{An exploratory revenue-adaptive rule} The protocol does not allow the specification
to be changed after the test run, so this analysis is exploratory: we looked for it after seeing the VAT$+$BT result. The development period
already singles out VAT$+$BT. It is the only revenue on which the unanchored GP was significantly more
accurate before 2013 ($1.98\%$ against $6.48\%$; Diebold--Mariano $p=0.028$ on absolute percentage error,
$0.041$ on squared log error and $0.043$ on CRPS; Table~\ref{tab:explore}). A rule that uses only the development period
--- anchor each revenue unless its development-period test favors the unanchored GP at the $5\%$ level ---
therefore keeps the unanchored GP for VAT$+$BT alone. On the test period it has a MAPE of $8.50\%$ and a
CRPS of $6.29$, recovers VAT$+$BT ($8.70\%$), lies $0.29$ points from theta ($p=0.64$), and has a
pooled-layer interval score of $63.2$. Two caveats limit what this shows: the rule rests on one test among
seven, which does not survive a Holm adjustment ($p=0.20$), and its gain over the frozen specification
comes from the revenue that motivated the rule, so we do not test that gain. A rule without a threshold,
the combination of the two GPs with weights inversely proportional to their mean squared errors
(inverse-MSE weights) \cite{bates1969} estimated from each revenue's
development-period errors, puts a weight of $0.85$ on the unanchored GP for VAT$+$BT and $0.40$ to $0.61$
elsewhere. It also recovers VAT$+$BT ($8.79\%$) but not the overall accuracy ($9.01\%$), because it moves
the other revenues toward the unanchored GP as well, at most cost for customs and excise. The two GPs are
thus complementary, and a revenue's own history before the forecast period can show where the learned
drift is the better guide; establishing such a rule would take more revenues or more years than we have.

\subsection{Longer horizons}\label{sec:horizons}

\begin{figure}[tbp]
\centering
\includegraphics[width=\textwidth]{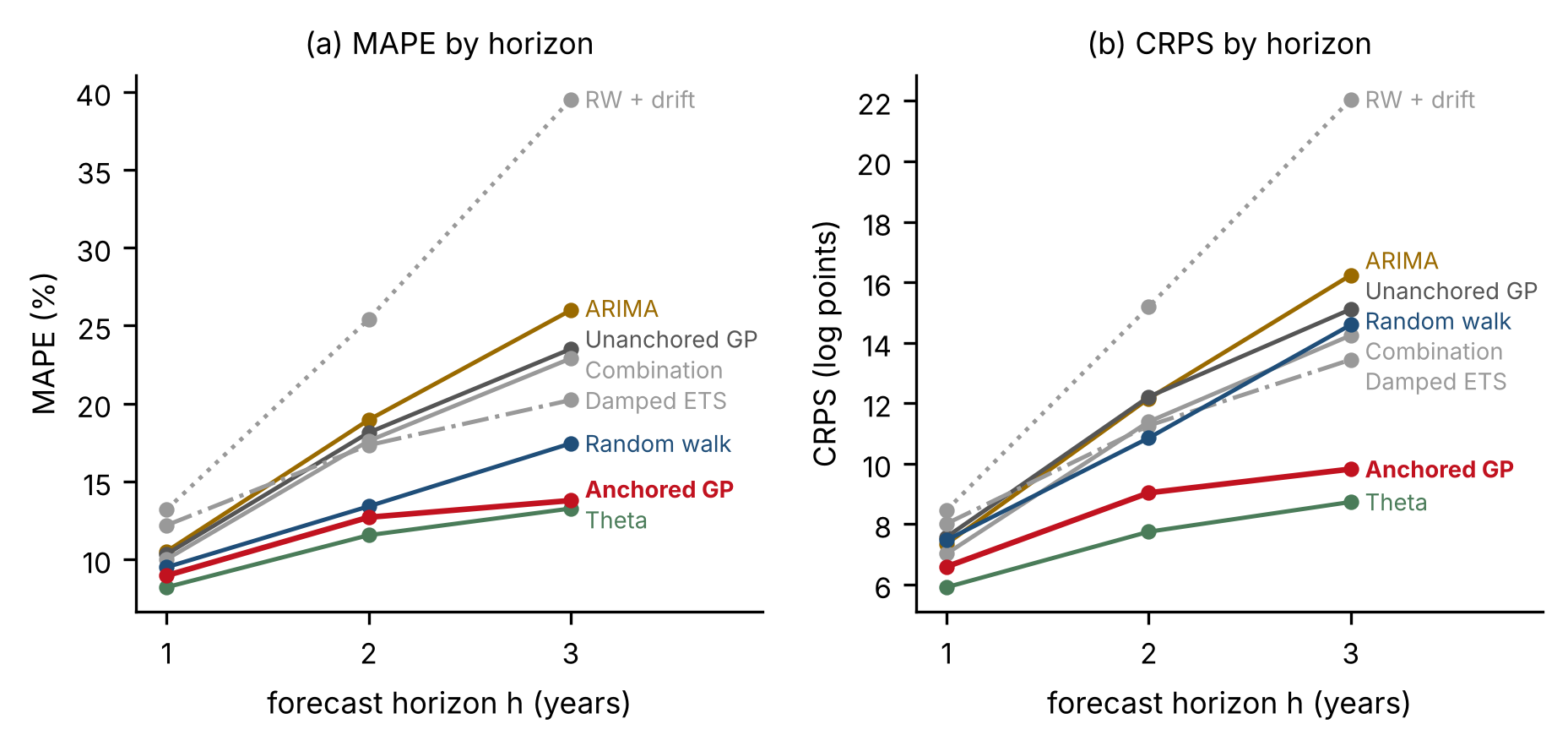}
\caption{Accuracy by forecast horizon. (a) MAPE. (b) CRPS (log points). RW is the random walk and
Combination the GP--ARIMA combination.}
\label{fig:horizons}
\end{figure}

Budget frameworks often look two or three years ahead. Table~\ref{tab:horizons} and
Figure~\ref{fig:horizons} report direct multi-step forecasts for horizons $h=1,2,3$. The GPs are
re-estimated at each horizon on cumulative growth over $h$ years, the anchored GP with $h$ times the theta
drift as its anchor, and the univariate benchmarks forecast $h$ steps from the origin. Target years whose
$h$-year window contains 2016 or 2020 are excluded, leaving 56 forecasts at $h=2$ and 42 at $h=3$. The anchored GP keeps its place at every
horizon: second to theta and ahead of every other forecaster, with MAPEs of $12.70\%$ and $13.78\%$ at
$h=2$ and $h=3$ against $11.55\%$ and $13.27\%$ for theta, and CRPS of $9.03$ and $9.82$ against $7.74$ and
$8.73$. Its errors grow far more slowly with the horizon than those of the unanchored GP ($18.14\%$ and
$23.50\%$), of ARIMA ($18.95\%$ and $25.99\%$), which extrapolates recent growth, and of the random walk
with drift ($25.41\%$ and $39.52\%$), which extrapolates mean past growth. The random walk falls further behind
as the horizon lengthens ($13.40\%$ and $17.44\%$), because growth stayed positive on average.

\begin{table}[tbp]
\tbl{Multi-step accuracy: MAPE, median absolute percentage error and CRPS by horizon.}
{\setlength{\tabcolsep}{4pt}\begin{tabular}{@{}lrrrrrrrrr@{}}
\toprule
 & \multicolumn{3}{c}{MAPE (\%)} & \multicolumn{3}{c}{Median APE (\%)} & \multicolumn{3}{c}{CRPS} \\
\cmidrule(lr){2-4}\cmidrule(lr){5-7}\cmidrule(l){8-10}
Forecaster & $h{=}1$ & $h{=}2$ & $h{=}3$ & $h{=}1$ & $h{=}2$ & $h{=}3$ & $h{=}1$ & $h{=}2$ & $h{=}3$ \\
\midrule
Anchored GP & 8.96 & 12.70 & 13.78 & 7.67 & 8.85 & 12.11 & 6.58 & 9.03 & 9.82 \\
Unanchored GP & 10.33 & 18.14 & 23.50 & 7.71 & 10.97 & 19.65 & 7.57 & 12.21 & 15.11 \\
GP--ARIMA combination & 10.00 & 17.60 & 22.89 & 7.33 & 12.87 & 20.04 & 7.01 & 11.38 & 14.24 \\
ARIMA(1,1,1) & 10.51 & 18.95 & 25.99 & 7.86 & 16.98 & 22.09 & 7.34 & 12.15 & 16.24 \\
Damped ETS & 12.19 & 17.33 & 20.23 & 9.95 & 15.06 & 17.74 & 8.01 & 11.25 & 13.44 \\
Theta & \textbf{8.21} & \textbf{11.55} & \textbf{13.27} & \textbf{5.78} & \textbf{8.59} & \textbf{8.68} & \textbf{5.90} & \textbf{7.74} & \textbf{8.73} \\
Random walk & 9.50 & 13.40 & 17.44 & 8.69 & 13.98 & 19.23 & 7.47 & 10.85 & 14.59 \\
Random walk with drift & 13.19 & 25.41 & 39.52 & 10.68 & 23.38 & 35.63 & 8.46 & 15.19 & 22.05 \\
\midrule
Forecasts evaluated & 70 & 56 & 42 & & & & & & \\
\bottomrule
\end{tabular}}
\tabnote{Note: Direct forecasts, excluding target years whose $h$-year window contains a shock year. Bold
marks the best forecaster in each column.}
\label{tab:horizons}
\end{table}

\subsection{A second round under a pre-specified protocol}\label{sec:round2}

After the test run we reviewed methods that might improve the anchored GP and tested the most promising
under a second protocol, written before any of its runs and recorded with a cryptographic hash of its
file, with the same development and test periods, a single test run, and every candidate reported (Table~\ref{tab:round2} in
Appendix~\ref{app:agp}). Its candidates respond to weaknesses that the first test run revealed, so the
test period is not a clean holdout for this round. The protocol made four choices in turn. The first was the anchor: theta, drifts
discounted with half-lives of 4, 8 or 16 years, a shrinkage of the trend learned from past one-step errors
and pooled across revenues, or one of two optimized theta methods \cite{fiorucci2016}. The second was the
GP correction: the round-1 correction, a smaller prior amplitude, hierarchical priors pooled across
revenues, a fixed set of twelve tax-base covariates with a regularized horseshoe prior
\cite{piironen2017}, a rank-one coregionalization across revenues \cite{bonilla2008}, or an
error-correction term. The third was whether to pool the forecast with the anchor's, with equal weights.
The fourth was the conformal layer: pooled, normalized by each revenue's past error scale, or adaptive
\cite{gibbs2021}.

The development period chose the learned shrinkage, whose MAPE there was $8.68\%$ against $8.94\%$ for
theta, the round-1 correction, the pool and the normalized layer. On the test period this specification
was less accurate than the anchored GP of round 1, with a MAPE of $9.62\%$ against $8.96\%$ and a CRPS of
$6.60$ against $6.58$, and significantly less accurate than theta ($p<0.001$), although its native
intervals covered $91\%$ of outcomes. The shrinkage learned in the high-growth years fell only from $0.82$
at the first test origin to $0.67$ at the last, so the anchor alone over-forecast growth by $6.6$ points a
year on average, and the two optimized theta methods by $7.1$ and $8.2$. None of the richer corrections
beat the round-1 correction by the protocol's margin on the development period or was more accurate on the
test period, and the normalized layer, best on the development period, had a higher test interval score
than the pooled layer for all 26 forecasters. Two results point the other way. The drift discounted with a
half-life of four years was the most accurate forecaster of the round ($7.88\%$; $p=0.096$ against theta)
but was within $1\%$ of theta on the development period. And in an exploratory analysis after the test
run, pooling the round-1 anchored GP with theta matched theta's accuracy ($8.26\%$), with native intervals
that covered $91\%$ of outcomes and a lower interval score than either ($62.7$). Rules learned from a
high-growth window misled in the slowdown; the conservative anchor of round 1 remains the safer choice.

\section{Discussion and conclusions}\label{sec:discussion}

\paragraph{Why anchoring works} The test period coincides with a structural slowdown in Shanghai's
revenue growth, from double-digit rates before 2013 to low single digits after (Figure~\ref{fig:growth}).
A forecaster that estimates its drift from the training window carries the early sample's growth forward
and over-forecasts: the random walk with drift, damped exponential smoothing and the AR(1) over-forecast by
8 to 10 log points a year on average and are among the least accurate methods, and the unanchored GP
suffers from the same problem in milder form (3.5 points).
The theta method avoids most of the bias by shrinking the estimated trend by half, a fixed rule rather than
a learned one. How the drift is handled is a general issue when growth changes over time: Fritz
et al.~\cite{fritz2025} extend the random walk with a locally estimated, time-varying drift and find that
combinations including it improve forecasts of GDP growth. The anchored GP takes theta's drift as given
and asks the GP only for deviations from it, so it inherits the robustness of the shrunk drift while
keeping the flexibility and the predictive distribution of a GP. The simulation shows the payoff of that
division of labor: little to lose when the covariates are uninformative, and the most accurate forecasts
when they are not.

\paragraph{What follows for practice} A budget office with thirty annual observations and a yearbook of
candidate indicators can use a covariate-based GP, provided that it is anchored on a robust univariate
forecast rather than left to learn the level of growth from a short window. On these data the anchored GP
is the most accurate of the covariate-based forecasters, competitive with the theta method and ahead of
the random walk on six of seven revenues, with intervals that are better calibrated than those of a
conventional GP, and its advantage over forecasters that learn their drift grows with the horizon.
Anchoring can also overshoot: on a revenue that the anchor already under-forecasts, as theta does VAT$+$BT,
the covariate correction cuts the forecast further, and that revenue's history before the forecast period
may favor the unanchored GP (Section~\ref{sec:vat}). Theta and the random walk remain the benchmarks to
report, and any interval forecast
should be calibrated and compared under one layer: with a handful of calibration scores per series,
pooling absolute errors across series is a simple way to avoid letting a single past miss set the width of
every later interval.

\paragraph{What the predictive distribution adds} A point forecast tells a budget office what revenue to
expect; a predictive distribution also tells it how far to rely on that figure --- the probability that
revenue falls short of the amount in the budget, or a cautious figure such as the lower end of the $90\%$
interval, at each horizon of a medium-term framework. Fully Bayesian inference is what makes these
quantities usable on windows this short: averaging over the posterior raises the coverage of the native
$90\%$ intervals from $67\%$ at the posterior mode to $81\%$. The spread also widens with the horizon, as
the errors do: the mean predictive standard deviation is $10.4$, $15.1$ and $16.6$ log points one, two
and three years ahead, against root mean squared errors of $12.1$, $15.5$ and $16.9$, and the native
intervals cover $81\%$, $84\%$ and $83\%$ of outcomes, against less than two-thirds for the unanchored GP
and $91\%$ or more for theta. Two limits remain. The native intervals still cover less than their nominal
$90\%$, and although the GP's variance responds to the covariates, widening where they leave the range of
the training years (Section~\ref{sec:background}), on these data it tracks the size of individual errors
only weakly (rank correlation $0.13$). The distribution thus conveys how large the errors typically are
rather than which forecasts will miss, and it should be calibrated before its probabilities are quoted,
as the pooled conformal layer does for the $90\%$ interval: keeping the GP's forecast and taking the width
from the past errors of all seven revenues, it covered $43$ of $49$ outcomes.

\paragraph{Limitations} The study covers one municipality and ten evaluation years per revenue, so the
tests have little power and several differences we report are not statistically resolved; the simulation
study addresses this only for the data-generating processes it specifies. The idea of anchoring was
conceived after the unanchored GP had been evaluated on the test period. The protocol fixed the remaining
choices on 2005--2012, but that period was one of high growth, unlike the test period, and a confirmation
on other provinces --- which we could not carry out --- would make the evidence for the design stronger.
The second round (Section~\ref{sec:round2}) shows what this can cost: the shrinkage of the trend that it
learned from those years over-forecast the slowdown.
The covariate corrections of the anchored GP are not informative year by year on these data, and on
VAT$+$BT, the one revenue that theta under-forecasts, they count the slowdown twice and the anchored GP
gives up the unanchored GP's lead; the development-period rule that recovers it is exploratory
(Section~\ref{sec:vat}). The posterior samples show a few divergent
transitions (29 in 10 of the 84 fits, at most six of 1{,}000 draws). The forecasts are pseudo
out-of-sample: they use final yearbook figures rather than the data vintages available at each origin.
Conformal coverage guarantees are approximate under serial dependence and structural change, and the
reconstruction of the VAT$+$BT series across the reform affects 2016 and 2017. We do not compare against
official budget-office forecasts, nor against Bayesian vector autoregressions or factor models.

\paragraph{Conclusions} We have evaluated Gaussian process regression as a forecaster of fiscal revenue,
for seven Shanghai revenue series and 153 candidate covariates, against strong benchmarks on identical
out-of-sample forecasts. A conventional semiparametric GP learns its drift from short, high-growth
training windows and falls behind the simplest benchmarks during a slowdown. Anchoring the GP on the theta
forecast, with fully Bayesian inference and Student-$t$ noise, turns it into the second most accurate of
twelve forecasters on both point and distributional accuracy, statistically indistinguishable from theta
and ahead of the random walk on six of seven revenues. Its native intervals are far better calibrated than
the conventional GP's, and its conformal intervals are nearly a quarter narrower. In simulation the same design
stays close to the benchmark when the covariates are uninformative and becomes the most accurate
forecaster when they carry signal. For short annual series with many candidate
predictors, a GP is most useful not as a replacement for a robust univariate forecast but as a correction
to it.


\section*{Acknowledgments}
The author thanks Professor John Peca-Medlin for valuable discussions.

\section*{Disclosure statement}
No potential conflict of interest was reported by the author(s).

\section*{Funding}
The author(s) reported there is no funding associated with the work featured in this article.

\section*{Data availability statement}
The data are compiled from the publicly available Shanghai Statistical Yearbook and the national
statistics of the National Bureau of Statistics of China (Appendix~\ref{app:data}). The cleaned dataset,
its construction log, the development protocols, and code that reproduces every number, table and figure
in this paper from that file are
available at \url{https://github.com/jeffjiacai/fiscal-revenue-forecasting}.
Every script is seeded and resolves paths relative to its own location; the repository's
README{} maps each script to the results it
produces.

\bibliographystyle{tfs}
\bibliography{references}

\appendix

\section{Data sources and construction}\label{app:data}

All series come from two official sources, the National Bureau of Statistics of China and the Shanghai
Bureau of Statistics, which publish them at
\url{https://data.stats.gov.cn/dg/website/page.html\#/pc/national/en/fsYearData} and
\url{http://tjj.sh.gov.cn/tjnj/index.html} respectively. The data are collected by these agencies under
legal mandate --- the Statistics Law of the People's Republic of China, the Regulations on the National
Population Census and related instruments --- which prescribe the collection procedures and impose reporting
obligations on respondents. They are the authoritative official statistics on which Chinese fiscal and
macroeconomic policy decisions are based, and collection is standardized and documented; we do not regard
the measurement process as a material source of bias for this analysis.

Three features of the raw series required construction rather than transcription, all documented in the
cleaning log distributed with the data. (i) Two discontinued taxes are merged into continuous aggregates:
business tax, which ends in 2015, into VAT$+$BT, and foreign-enterprise income tax, which ends in 2008,
into CIT. (ii) Three early-sample covariate values are linearly interpolated; all precede the first
forecast origin. (iii) Eleven covariates with missing values in recent years are dropped after a check
that each is largely explained by complete series (in-sample $R^2$ on its three best complete correlates
between $0.59$ and $1.00$), so no value in the forecast period is imputed.

\section{Further results for the unanchored GP}\label{app:gp}

\subsection{Kernel and specification checks}

\begin{figure}[H]
\centering
\includegraphics[width=\textwidth]{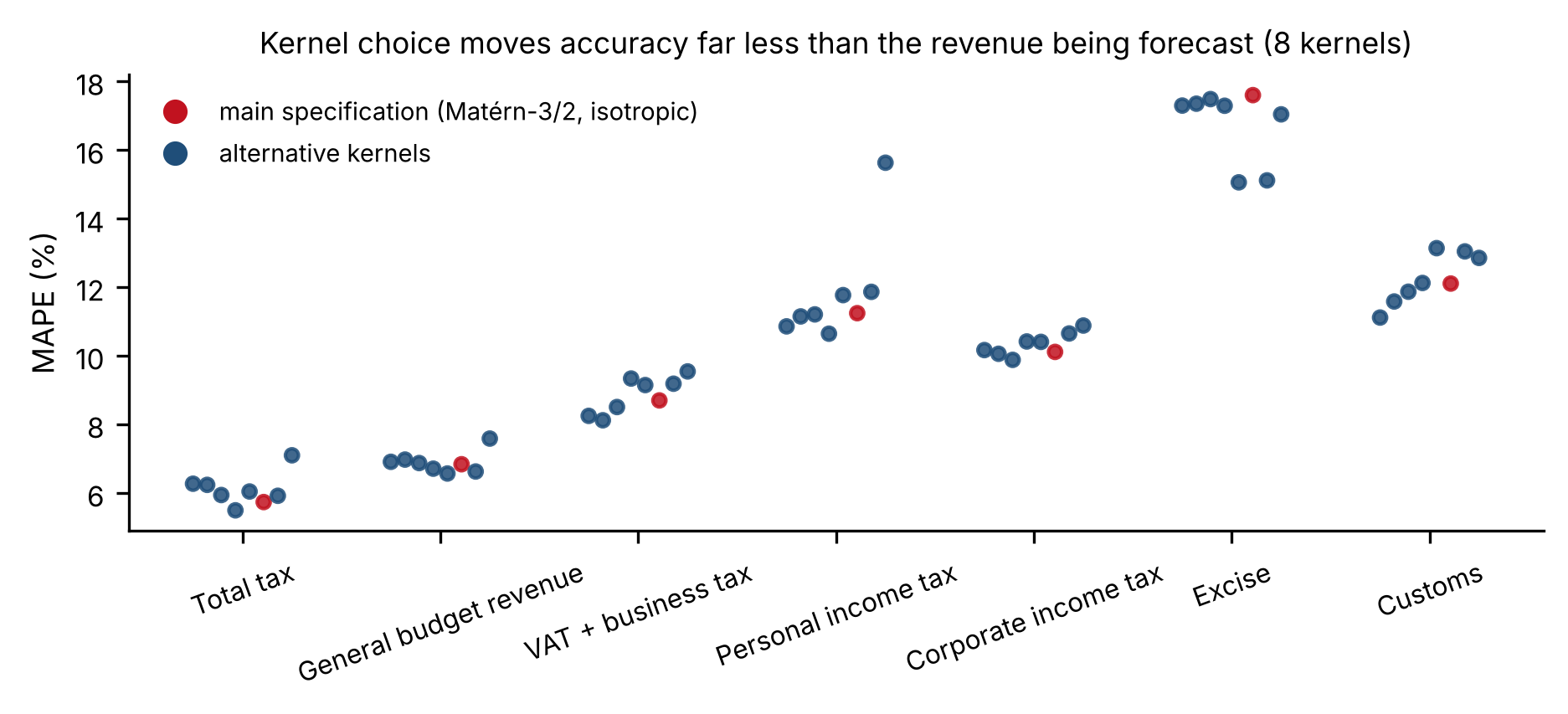}
\caption{MAPE by revenue for the eight kernels of Table~\ref{tab:kernels}: accuracy depends far more on
which revenue is forecast than on the kernel.}
\label{fig:kernels}
\end{figure}

Table~\ref{tab:kernels} and Figure~\ref{fig:kernels} vary the kernel on the covariate block of the
unanchored GP (Section~\ref{sec:gp}), holding its mean function, covariates, forecast origins and
optimizer fixed. Table~\ref{tab:spec} replaces the shock indicators by alternative sets and, in its last
row, replaces the covariates selected inside each training window by a fixed, theory-defined set per
revenue (output and value-added indices for the broad aggregates, wages and household income for personal
income tax, industrial output for corporate income tax, retail sales and vehicle output for excise, trade
values for customs). Section~\ref{sec:helps} discusses both tables.

\begin{table}[H]
\tbl{Kernel robustness of the unanchored GP: one-step-ahead MAPE (\%), excluding shock years.}
{\setlength{\tabcolsep}{3.6pt}\begin{tabular}{@{}lrrrrrrrr@{}}
\toprule
Kernel on the covariate block & Total tax & Gen.\ budget & VAT$+$BT & PIT & CIT & Excise & Customs & Mean \\
\midrule
Mat\'ern-3/2, isotropic (main specification) & 5.73 & 6.84 & 8.70 & 11.24 & 10.11 & 17.60 & 12.11 & 10.33 \\
Mat\'ern-1/2, isotropic & 5.49 & 6.71 & 9.34 & 10.64 & 10.42 & 17.29 & 12.12 & 10.29 \\
Mat\'ern-5/2, isotropic & 5.94 & 6.87 & 8.50 & 11.21 & 9.88 & 17.49 & 11.87 & 10.25 \\
Squared exponential, isotropic & 6.27 & 6.91 & 8.25 & 10.86 & 10.17 & 17.30 & 11.11 & 10.12 \\
Rational quadratic, isotropic & 6.23 & 6.97 & 8.12 & 11.15 & 10.06 & 17.35 & 11.58 & 10.21 \\
Mat\'ern-3/2, ARD & 5.92 & 6.62 & 9.18 & 11.86 & 10.65 & 15.11 & 13.04 & 10.34 \\
Mat\'ern-5/2, ARD & 6.04 & 6.57 & 9.14 & 11.77 & 10.40 & 15.06 & 13.14 & 10.30 \\
Mat\'ern-3/2 $+$ linear, isotropic & 7.10 & 7.58 & 9.54 & 15.63 & 10.88 & 17.04 & 12.85 & 11.52 \\
\bottomrule
\end{tabular}}
\tabnote{Note: Only the kernel on the covariate block changes; the mean function, covariates, forecast
origins and optimizer are those of the main specification of Section~\ref{sec:gp}.}
\label{tab:kernels}
\end{table}

\begin{table}[H]
\tbl{Specification checks of the unanchored GP: alternative shock indicators and a fixed theory-defined
covariate set. MAPE (\%), excluding shock years.}
{\setlength{\tabcolsep}{3.6pt}\begin{tabular}{@{}>{\raggedright\arraybackslash}p{0.29\textwidth}rrrrrrrr@{}}
\toprule
Specification & Total tax & Gen.\ budget & VAT$+$BT & PIT & CIT & Excise & Customs & Mean \\
\midrule
Main specification: selected covariates, indicators 2008, 2016, 2020 & 5.73 & 6.84 & 8.70 & 11.24 & 10.11 & 17.60 & 12.11 & 10.33 \\
Indicators 2008, 2016, 2019, 2020, 2022 for every revenue & 5.86 & 6.85 & 8.76 & 11.26 & 10.36 & 17.38 & 12.25 & 10.39 \\
Indicators assigned by tax mechanics & 5.86 & 6.86 & 8.76 & 11.21 & 10.15 & 17.38 & 12.09 & 10.33 \\
Theory-defined covariates instead of selected ones & 9.09 & 6.07 & 11.68 & 11.70 & 12.85 & 14.34 & 17.53 & 11.89 \\
\bottomrule
\end{tabular}}
\label{tab:spec}
\end{table}

\subsection{Turnover of the selected covariates}

The covariates are screened and selected inside every training window (Section~\ref{sec:selection}), so
the set entering the GP changes from origin to origin. Table~\ref{tab:turnover} summarizes how much.

\begin{table}[H]
\tbl{Turnover of the covariates selected inside the training windows of the unanchored GP over the
twelve forecast origins.}
{\begin{tabular}{@{}lrrrr@{}}
\toprule
Revenue & Selected per origin (mean) & Distinct covariates & Overlap & Selected at every origin \\
\midrule
Total tax & 5.00 & 13 & 0.69 & 1 \\
General budget revenue & 5.00 & 19 & 0.51 & 0 \\
VAT $+$ business tax & 5.00 & 17 & 0.55 & 0 \\
Personal income tax & 5.00 & 20 & 0.42 & 0 \\
Corporate income tax & 5.00 & 15 & 0.56 & 1 \\
Excise & 4.25 & 16 & 0.40 & 0 \\
Customs & 5.00 & 17 & 0.58 & 1 \\
\bottomrule
\end{tabular}}
\tabnote{Note: Overlap is the mean Jaccard index of the sets selected at consecutive origins.}
\label{tab:turnover}
\end{table}

\subsection{Pairwise tests}

Table~\ref{tab:tests} reports the pairwise Diebold--Mariano tests of the unanchored GP against the
benchmarks, and of the GP--ARIMA combination and ARIMA against the random walk, under the per-series
conformal layer.

\begin{table}[H]
\tbl{Diebold--Mariano tests of the unanchored GP, with the Harvey--Leybourne--Newbold correction.}
{\setlength{\tabcolsep}{2.4pt}\small\adjustbox{max width=\textwidth}{\begin{tabular}{@{}lrrrrrrrrrc@{}}
\toprule
 & \multicolumn{3}{c}{APE (70)} & \multicolumn{3}{c}{CRPS (70)} & \multicolumn{3}{c}{Interval score (49)} & \\
\cmidrule(lr){2-4}\cmidrule(lr){5-7}\cmidrule(lr){8-10}
Comparison & $\bar\delta$ & $p$ & $p_{\text{yr}}$ & $\bar\delta$ & $p$ & $p_{\text{yr}}$ & $\bar\delta$ & $p$ & $p_{\text{yr}}$ & Rev.\ won \\
\midrule
Unanchored GP vs Random walk & $+0.84$ & 0.458 & 0.694 & $+0.10$ & 0.884 & 0.926 & $+46.5$ & $<$0.001 & 0.007 & 4/7 \\
Unanchored GP vs Theta & $+2.12$ & 0.009 & 0.117 & $+1.66$ & 0.005 & 0.073 & $+38.8$ & 0.004 & 0.019 & 1/7 \\
Unanchored GP vs ARIMA(1,1,1) & $-0.18$ & 0.844 & 0.906 & $+0.23$ & 0.692 & 0.805 & $+19.5$ & 0.017 & 0.160 & 4/7 \\
Unanchored GP vs Random forest & $+0.03$ & 0.962 & 0.969 & $+0.55$ & 0.249 & 0.367 & $+26.9$ & 0.028 & 0.079 & 4/7 \\
Unanchored GP vs GP, AR term in kernel & $-0.60$ & 0.242 & 0.079 & $-0.27$ & 0.485 & 0.308 & $+9.7$ & 0.082 & 0.138 & 5/7 \\
Unanchored GP vs AR(1), no covariates & $-1.89$ & 0.063 & 0.213 & $-0.63$ & 0.317 & 0.496 & $+11.5$ & 0.302 & 0.429 & 5/7 \\
Unanchored GP vs Elastic net & $-2.49$ & 0.007 & 0.052 & $-2.60$ & 0.004 & 0.037 & $+4.0$ & 0.772 & 0.548 & 6/7 \\
Unanchored GP vs Damped ETS & $-1.86$ & 0.124 & 0.242 & $-0.44$ & 0.645 & 0.685 & $+36.1$ & 0.028 & 0.020 & 5/7 \\
Unanchored GP vs Random walk with drift & $-2.86$ & 0.007 & 0.076 & $-0.89$ & 0.229 & 0.388 & $+18.4$ & 0.204 & 0.344 & 6/7 \\
Combination vs Random walk & $+0.51$ & 0.592 & 0.761 & $-0.45$ & 0.452 & 0.590 & $+31.0$ & 0.009 & 0.040 & 4/7 \\
ARIMA(1,1,1) vs Random walk & $+1.01$ & 0.272 & 0.483 & $-0.12$ & 0.834 & 0.869 & $+27.0$ & 0.014 & 0.102 & 3/7 \\
\bottomrule
\end{tabular}}}
\tabnote{Note: $\bar\delta$ is the mean loss of the first forecaster minus that of the second (negative
favors the first); $p$ pools all revenue-years, $p_{\text{yr}}$ uses the cross-revenue average in each
year. The interval score refers to the per-series conformal layer. ``Rev.\ won'' counts the revenues on
which the first forecaster has the lower MAPE.}
\label{tab:tests}
\end{table}

\section{Further results for the anchored GP}\label{app:agp}

\subsection{Every candidate of the protocol}

The protocol of Section~\ref{sec:origins} examined nine anchored-GP candidates on the development period
(Table~\ref{tab:dev}) and froze candidate 7 before any test-period run. Table~\ref{tab:variants} reports
all nine on the test period. The protocol and the record of the frozen specification, with the time at
which each was written, are part of the replication files (\texttt{protocol/IMPROVEMENT\_PROTOCOL.md} and
\texttt{protocol/FROZEN.md}).

\begin{table}[H]
\tbl{Every anchored-GP candidate on the test period: one-step-ahead accuracy, 2013--2024, excluding the
shock years.}
{\setlength{\tabcolsep}{4pt}\begin{tabular}{@{}>{\raggedright\arraybackslash}p{0.42\textwidth}rrrrrr@{}}
\toprule
Candidate & MAPE & MdAPE & CRPS & Native cov. & IS, per-series & IS, pooled \\
\midrule
1. Theta anchor, selected covariates, MAP & 9.24 & 6.61 & 6.99 & 67.1 & 105.0 & 63.8 \\
2. Theta anchor, two targeted factors, MAP & 9.05 & 7.09 & 6.58 & 80.0 & 74.6 & 66.7 \\
3. Random-walk anchor, selected covariates, MAP & 11.78 & 10.46 & 10.12 & 51.4 & 107.6 & 72.6 \\
4. Random-walk anchor, two targeted factors, MAP & 11.42 & 10.75 & 9.52 & 57.1 & 84.7 & 66.2 \\
5. Theta anchor, selected covariates, MAP pooled across revenues & 10.07 & 8.59 & 7.45 & 65.7 & 95.3 & 64.1 \\
6. Theta anchor, selected covariates, NUTS, Gaussian noise & 8.83 & 6.77 & 6.53 & 80.0 & 89.0 & 64.7 \\
7. Theta anchor, selected covariates, NUTS, Student-$t$ noise (frozen) & 8.96 & 7.67 & 6.58 & 81.4 & 86.7 & 64.4 \\
8. As row 1, uncentered deviations & 10.08 & 7.87 & 7.27 & 68.6 & 110.9 & 64.3 \\
9. As row 2, uncentered deviations & 9.76 & 7.34 & 6.82 & 75.7 & 77.8 & 63.0 \\
\bottomrule
\end{tabular}}
\tabnote{Note: MAPE, median absolute percentage error (MdAPE) and CRPS over the 70 forecasts that exclude the shock years;
native coverage of the $90\%$ predictive interval (\%); interval scores (IS) of the conformal $90\%$
intervals over the 49 conformal evaluation points under the per-series and the pooled layer. MAP is the
posterior mode and NUTS the No-U-Turn sampler. Candidates 8 and 9 carry the window-mean deviation into the
forecast and were not eligible for selection.}
\label{tab:variants}
\end{table}

\subsection{Robustness of the interval comparison}

Table~\ref{tab:robust} recomputes the conformal intervals of Section~\ref{sec:intervals} under eight
variants. Panel (a) varies the per-series layer of equation~\eqref{eq:conf}: the scores are normalized by
the predictive standard deviation or absolute, and the shock years are kept in or left out of the
calibration set. Panel (b) varies the pooled layer in the same way. In the last column of each panel,
VAT$+$BT in 2017, the year after the completion of the VAT reform in which the merged series rebounded by
$47\%$, is treated as a shock year of that series: it is dropped from evaluation and from the calibration
scores of later origins. Across all eight variants the random walk has the lowest interval score, and the
anchored GP's is lower than the unanchored GP's.

\begin{table}[H]
\tbl{Robustness of the interval comparison: interval score of the conformal $90\%$ intervals under eight
calibration variants.}
{\setlength{\tabcolsep}{3pt}\small\adjustbox{max width=\textwidth}{\begin{tabular}{@{}lccccc@{}}
\toprule
\multicolumn{6}{@{}l}{\emph{(a) Per-series layer}} \\
 & \multicolumn{2}{c}{Normalized scores} & \multicolumn{2}{c}{Absolute scores} & VAT$+$BT 2017 \\
\cmidrule(lr){2-3}\cmidrule(lr){4-5}
Forecaster & all origins & shock yrs out & all origins & shock yrs out & as shock year \\
\midrule
Anchored GP & 86.7 (0.016) & 91.3 (0.022) & 72.5 (0.186) & 78.4 (0.131) & 64.7 (0.337) \\
Unanchored GP & 109.7 ($<$0.001) & 113.3 ($<$0.001) & 76.6 (0.087) & 86.4 (0.032) & 81.3 (0.025) \\
GP, AR in kernel & 100.0 (0.006) & 104.3 (0.004) & 70.5 (0.364) & 82.4 (0.063) & 81.1 (0.029) \\
Random forest & 82.8 (0.180) & 91.2 (0.042) & 70.4 (0.453) & 81.3 (0.149) & 74.6 (0.116) \\
GP--ARIMA comb. & 94.2 (0.009) & 101.3 (0.007) & 77.8 (0.102) & 85.5 (0.069) & 66.7 (0.254) \\
ARIMA(1,1,1) & 90.2 (0.014) & 100.6 (0.011) & 81.9 (0.048) & 88.8 (0.056) & 70.4 (0.151) \\
Damped ETS & 73.6 (0.371) & 74.0 (0.627) & 67.5 (0.601) & 70.4 (0.680) & 75.0 (0.034) \\
Theta & 70.9 (0.589) & 82.6 (0.195) & 65.7 (0.717) & 76.1 (0.335) & 71.2 (0.214) \\
Random walk & 63.2 & 66.6 & 61.3 & 64.1 & 54.8 \\
\addlinespace
Coverage (\%), anchored GP & 87.8 & 85.7 & 85.7 & 83.7 & 87.5 \\
Coverage (\%), unanchored GP & 91.8 & 89.8 & 81.6 & 75.5 & 91.7 \\
Coverage (\%), random walk & 83.7 & 83.7 & 87.8 & 85.7 & 81.2 \\
\midrule
\multicolumn{6}{@{}l}{\emph{(b) Pooled layer: absolute scores of all seven revenues}} \\
Forecaster & all origins & shock yrs out & VAT$+$BT 2017 & & \\
 & & & as shock year & & \\
\midrule
Anchored GP & 64.4 (0.156) & 65.9 (0.107) & 54.8 (0.289) &  &  \\
Unanchored GP & 77.6 (0.003) & 77.1 (0.014) & 67.0 (0.072) &  &  \\
GP, AR in kernel & 68.0 (0.018) & 68.8 (0.021) & 63.5 (0.028) &  &  \\
Random forest & 66.4 (0.184) & 69.2 (0.152) & 59.7 (0.230) &  &  \\
GP--ARIMA comb. & 73.1 (0.008) & 69.3 (0.025) & 57.2 (0.182) &  &  \\
ARIMA(1,1,1) & 71.9 (0.012) & 71.3 (0.011) & 58.6 (0.032) &  &  \\
Damped ETS & 59.7 (0.499) & 57.2 (0.835) & 57.3 (0.054) &  &  \\
Theta & 63.3 (0.267) & 65.4 (0.242) & 57.9 (0.289) &  &  \\
Random walk & 53.9 & 55.2 & 47.7 &  &  \\
\addlinespace
Coverage (\%), anchored GP & 87.8 & 85.7 & 85.4 &  &  \\
Coverage (\%), unanchored GP & 85.7 & 85.7 & 83.3 &  &  \\
Coverage (\%), random walk & 85.7 & 87.8 & 83.3 &  &  \\
\bottomrule
\end{tabular}}}
\tabnote{Note: Interval scores in log points over the 49 conformal evaluation points (48 when
VAT$+$BT in 2017 is treated as a shock year). In parentheses, the Diebold--Mariano $p$-value of the
difference with the random walk, pooling all revenue-years. The coverage rows give the empirical coverage
of the anchored GP, the unanchored GP and the random walk.}
\label{tab:robust}
\end{table}

\subsection{The second round}

Table~\ref{tab:round2} reports every candidate of the second protocol of Section~\ref{sec:round2}. The
protocol is \texttt{protocol/IMPROVEMENT\_PROTOCOL\_2.md} in the replication files, and its hash and the
frozen choice are recorded in \texttt{protocol/FROZEN.md}. It chose the anchor by the lowest development MAPE, the correction
by the lowest development CRPS, and the pool and the conformal layer by the lowest development CRPS and
interval score, each time keeping the incumbent unless a challenger was at least $1\%$ better. The two
corrections on the curated covariates were eligible only if they correlated positively with the anchor's
errors on the development period, which both did. The normalized layer had the lowest mean development
interval score ($72.8$, against $81.9$ for the pooled layer and $84.8$ for the adaptive layer) and was
frozen; on the test period the frozen specification's interval score under it was $86.8$, against the
$67.1$ under the pooled layer reported in the table. Panel (d) was added after the test run and is
exploratory.

\begin{table}[H]
\tbl{The second round: every candidate on the development (2005--2012) and test
(2013--2024) periods.}
{\setlength{\tabcolsep}{3.5pt}\small\adjustbox{max width=\textwidth}{\begin{tabular}{@{}>{\raggedright\arraybackslash}p{0.40\textwidth}rrrrrrr@{}}
\toprule
 & \multicolumn{2}{c}{Development} & \multicolumn{5}{c}{Test} \\
\cmidrule(lr){2-3}\cmidrule(l){4-8}
Candidate & MAPE & CRPS & MAPE & CRPS & Bias & Cov. & IS \\
\midrule
\multicolumn{8}{@{}l}{\emph{(a) Step 1: the anchor on its own}} \\
\quad Theta & 8.94 & 7.40 & 8.21 & 5.90 & $-2.5$ & 91.4 & 63.3 \\
\quad Discounted drift, half-life 4 & 8.91 & 7.38 & 7.88 & 5.94 & $-1.1$ & 91.4 & 62.0 \\
\quad Discounted drift, half-life 8 & 8.93 & 7.39 & 8.02 & 5.98 & $-1.9$ & 91.4 & 62.9 \\
\quad Discounted drift, half-life 16 & 8.94 & 7.40 & 8.12 & 6.02 & $-2.2$ & 91.4 & 63.2 \\
\quad Learned shrinkage, pooled (chosen) & 8.68 & 6.76 & 10.15 & 6.84 & $-6.6$ & 90.0 & 64.2 \\
\quad Dynamic optimized theta & 8.74 & 6.75 & 10.64 & 7.07 & $-7.1$ & 88.6 & 66.0 \\
\quad AutoTheta & 9.23 & 7.05 & 11.41 & 7.47 & $-8.2$ & 90.0 & 64.1 \\
\multicolumn{8}{@{}l}{\emph{(b) Step 2: GP corrections on the chosen anchor}} \\
\quad Round-1 correction (chosen) & 8.39 & 6.88 & 9.64 & 6.85 & $-2.8$ & 88.6 & 71.0 \\
\quad Smaller prior amplitude & 8.75 & 7.03 & 9.95 & 6.98 & $-4.3$ & 92.9 & 69.3 \\
\quad Hierarchical priors & 8.55 & 6.94 & 10.08 & 7.14 & $-1.6$ & 81.4 & 68.8 \\
\quad Curated covariates, horseshoe & 8.94 & 7.37 & 9.84 & 6.91 & $-4.3$ & 90.0 & 74.7 \\
\quad Rank-one coregionalization & 8.81 & 6.86 & 10.32 & 7.12 & $-5.2$ & 88.6 & 72.7 \\
\quad Gaussian noise, error correction & 9.00 & 7.10 & 10.45 & 7.34 & $-3.8$ & 84.3 & 75.5 \\
\multicolumn{8}{@{}l}{\emph{(c) Step 3: equal-weight pool with the anchor}} \\
\quad Frozen specification & 8.28 & 6.67 & 9.62 & 6.60 & $-4.7$ & 91.4 & 67.1 \\
\midrule
\multicolumn{8}{@{}l}{\emph{(d) Exploratory, after the test run: the corrections on the theta anchor}} \\
\quad Round-1 anchored GP & 9.12 & 7.72 & 8.96 & 6.58 & $0.9$ & 81.4 & 64.4 \\
\quad Smaller prior amplitude & 9.42 & 7.77 & 8.65 & 6.46 & $-0.6$ & 90.0 & 69.1 \\
\quad Hierarchical priors & 9.19 & 7.84 & 9.92 & 7.31 & $1.8$ & 68.6 & 65.6 \\
\quad Curated covariates, horseshoe & 10.02 & 7.93 & 8.81 & 6.49 & $-0.6$ & 91.4 & 69.2 \\
\quad Rank-one coregionalization & 9.19 & 7.64 & 9.11 & 6.54 & $-1.5$ & 90.0 & 69.2 \\
\quad Gaussian noise, error correction & 8.89 & 7.70 & 9.33 & 6.86 & $1.2$ & 82.9 & 66.0 \\
\quad Anchored GP pooled with theta & 8.86 & 7.42 & 8.26 & 6.00 & $-0.8$ & 91.4 & 62.7 \\
\bottomrule
\end{tabular}}}
\tabnote{Note: One-step forecasts excluding the shock years (49 development and 70 test revenue-years).
MAPE in \%; CRPS in log points; Bias is the mean of actual minus forecast growth (log points), so negative values are over-forecasts; Cov.\ is the native coverage of the $90\%$ predictive
interval (\%); IS is the interval score of the pooled conformal layer on the 49 test evaluation points. An
anchor used on its own takes the root mean squared error of its past forecasts as predictive standard
deviation, and theta the statsmodels interval. Panels (b) and (c) use the anchor chosen in panel (a).
Panel (d) is exploratory: it was added after the test results had been seen.}
\label{tab:round2}
\end{table}

\subsection{Kernel choice}

Table~\ref{tab:kernelchoice} reports the kernel comparison of Section~\ref{sec:helps}, which was added
after the test run and is exploratory. Panel (a) refits the frozen anchored GP with the kernel changed and
everything else --- origins, covariate selection, priors, sampler settings and seed --- held fixed; with
the Mat\'ern-$3/2$ the refit reproduces the frozen specification's forecasts exactly. ARD gives each input
its own length-scale with the prior of Section~\ref{sec:bayes}; the rational quadratic kernel
$\sigma_f^2(1+r^2/(2\alpha\ell^2))^{-\alpha}$, with $r=\lVert z-z'\rVert$, has
$\alpha\sim\text{LogNormal}(0,1)$; and the linear kernel is $\sigma_l^2\,z^\top z'/D$, with
$\sigma_l\sim\text{HalfNormal}(0.5)$ and $D$ the number of inputs. The simulation columns refit the
posterior-mode form of the anchored GP used in Section~\ref{sec:sim} on the same 100 replications of each
DGP. Panel (b) scores the unanchored GP's forecasts of Table~\ref{tab:kernels} on the probabilistic
criteria.

\begin{table}[H]
\tbl{Kernel choice: one-step forecasts with other kernels on the covariate block (exploratory, added after
the test run).}
{\setlength{\tabcolsep}{4.5pt}\small\adjustbox{max width=\textwidth}{\begin{tabular}{@{}lrrrrrrrrrr@{}}
\toprule
 & \multicolumn{2}{c}{Development} & \multicolumn{5}{c}{Test} & \multicolumn{3}{c}{Simulation, MAPE} \\
\cmidrule(lr){2-3}\cmidrule(lr){4-8}\cmidrule(l){9-11}
Kernel & MAPE & CRPS & MAPE & CRPS & Cov. & IS & $p_{\text{yr}}$ & DGP1 & DGP2 & DGP3 \\
\midrule
\multicolumn{11}{@{}l}{\emph{(a) Anchored GP}} \\
\quad Mat\'ern-3/2 (frozen) & 9.12 & 7.72 & 8.96 & 6.58 & 81.4 & 64.4 & -- & 5.44 & 6.61 & 7.99 \\
\quad Mat\'ern-1/2 & 9.11 & 7.62 & 8.63 & 6.41 & 88.6 & 67.4 & 0.091 & 5.27 & 6.56 & 7.82 \\
\quad Mat\'ern-5/2 & 9.10 & 7.75 & 9.04 & 6.63 & 81.4 & 64.5 & 0.082 & 5.47 & 6.62 & 8.04 \\
\quad Squared exponential & 9.12 & 7.85 & 9.19 & 6.74 & 81.4 & 65.2 & 0.036 & 5.53 & 6.62 & 8.11 \\
\quad Rational quadratic & 9.13 & 7.76 & 9.00 & 6.64 & 81.4 & 64.9 & 0.495 & 5.39 & 6.60 & 7.92 \\
\quad Mat\'ern-3/2, ARD & 9.11 & 7.70 & 8.74 & 6.48 & 85.7 & 64.9 & 0.126 & 5.44 & 6.81 & 8.07 \\
\quad Mat\'ern-5/2, ARD & 9.13 & 7.73 & 8.78 & 6.50 & 84.3 & 64.6 & 0.175 & 5.49 & 6.88 & 8.13 \\
\quad Mat\'ern-3/2 $+$ linear & 11.74 & 9.85 & 9.96 & 7.69 & 70.0 & 75.5 & 0.036 & 6.14 & 6.67 & 8.65 \\
\quad Linear & 12.02 & 10.28 & 9.99 & 7.82 & 70.0 & 77.2 & 0.031 & 6.15 & 6.65 & 8.63 \\
\quad No GP: anchor and persistence & 9.42 & 7.79 & 8.72 & 6.53 & 90.0 & 70.5 & 0.778 & 5.07 & 7.49 & 7.51 \\
\quad Theta (benchmark) & 8.94 & 7.40 & 8.21 & 5.90 & 91.4 & 63.3 & -- & 5.13 & 8.51 & 7.26 \\
\midrule
\multicolumn{11}{@{}l}{\emph{(b) Unanchored GP (the forecasts of Table~\ref{tab:kernels})}} \\
\quad Mat\'ern-3/2 (main specification) & & & 10.33 & 7.57 & 65.7 & 77.6 & -- & & & \\
\quad Mat\'ern-1/2 & & & 10.29 & 7.31 & 77.1 & 73.3 & 0.873 & & & \\
\quad Mat\'ern-5/2 & & & 10.25 & 7.60 & 64.3 & 80.2 & 0.399 & & & \\
\quad Squared exponential & & & 10.12 & 7.63 & 62.9 & 81.5 & 0.337 & & & \\
\quad Rational quadratic & & & 10.21 & 7.67 & 62.9 & 82.0 & 0.528 & & & \\
\quad Mat\'ern-3/2, ARD & & & 10.34 & 7.60 & 65.7 & 71.1 & 0.985 & & & \\
\quad Mat\'ern-5/2, ARD & & & 10.30 & 7.66 & 61.4 & 70.9 & 0.960 & & & \\
\quad Mat\'ern-3/2 $+$ linear & & & 11.52 & 8.88 & 48.6 & 88.6 & 0.131 & & & \\
\bottomrule
\end{tabular}}}
\tabnote{Note: Forecasts excluding the shock years (49 development and 70 test revenue-years). Kernels are
isotropic unless marked ARD. MAPE in \%; CRPS in log points; Cov.\ is the native coverage of
the $90\%$ predictive interval (\%); IS is the interval score of the pooled conformal layer on the 49 test
evaluation points; $p_{\text{yr}}$ is the Diebold--Mariano $p$-value of the difference in absolute
percentage error with the Mat\'ern-$3/2$ of the same panel, on the cross-revenue average in each year. The
simulation columns give the anchored GP's MAPE over the 100 replications of each DGP, in posterior-mode
form.}
\label{tab:kernelchoice}
\end{table}

\section{VAT plus business tax}\label{app:vat}

\subsection{The anchored GP's correction by year}

Table~\ref{tab:vatmech} supports Section~\ref{sec:vat}. For each one-step forecast of VAT$+$BT it gives
realized growth, the theta anchor, and the frozen anchored GP's correction to the anchor, split into the
persistence part, $\mathrm{E}[\beta]\,(d_{t-1}-\bar d_{-1})$ with $\bar d_{-1}$ the window average of the lagged
deviations, and the covariate part, the remainder. Because the predictive mean is linear in $\beta$, the
split of the posterior predictive mean is exact. The table also gives the window-average deviation $\bar d$
that the correction is measured from, the posterior mean of the persistence coefficient under Student-$t$
and Gaussian noise, and the forecasts of the frozen specification, of the Gaussian-noise candidate and of
the unanchored GP.

\begin{table}[H]
\tbl{VAT plus business tax: realized growth, the anchor, and the anchored GP's correction and forecasts by
year (log points).}
{\setlength{\tabcolsep}{3pt}\small\adjustbox{max width=\textwidth}{\begin{tabular}{@{}lrrrrrrrrrrr@{}}
\toprule
 & & & \multicolumn{3}{c}{Correction} & & \multicolumn{2}{c}{Persistence coef.} & \multicolumn{3}{c}{Forecast growth} \\
\cmidrule(lr){4-6}\cmidrule(lr){8-9}\cmidrule(l){10-12}
Year & Actual & Anchor & Total & Pers. & Cov. & $\bar d$ & $t$ & Gauss. & Frozen & Gauss. & Unanch. \\
\midrule
2013 & $10.5$ & $7.2$ & $-2.6$ & $-1.0$ & $-1.6$ & $6.1$ & $0.26$ & $0.27$ & $4.7$ & $4.6$ & $10.7$ \\
2014 & $8.8$ & $7.1$ & $-3.3$ & $-0.7$ & $-2.5$ & $5.9$ & $0.26$ & $0.26$ & $3.8$ & $3.8$ & $10.3$ \\
2015 & $6.3$ & $6.9$ & $-3.6$ & $-1.0$ & $-2.6$ & $5.7$ & $0.24$ & $0.25$ & $3.3$ & $3.4$ & $10.7$ \\
2016$^{a}$ & $-15.1$ & $6.8$ & $-4.6$ & $-1.7$ & $-3.0$ & $5.4$ & $0.26$ & $0.26$ & $2.1$ & $2.2$ & $8.7$ \\
2017 & $38.4$ & $6.5$ & $-13.9$ & $-5.2$ & $-8.7$ & $4.0$ & $0.19$ & $0.19$ & $-7.4$ & $-7.4$ & $-6.4$ \\
2018 & $6.6$ & $6.4$ & $6.0$ & $5.0$ & $1.0$ & $5.3$ & $0.18$ & $-0.25$ & $12.4$ & $7.8$ & $9.6$ \\
2019 & $5.3$ & $6.4$ & $-4.2$ & $0.0$ & $-4.2$ & $5.1$ & $-0.01$ & $-0.23$ & $2.1$ & $1.5$ & $9.8$ \\
2020$^{a}$ & $-17.2$ & $6.2$ & $-1.7$ & $0.0$ & $-1.7$ & $4.8$ & $0.00$ & $-0.24$ & $4.6$ & $5.7$ & $14.9$ \\
2021 & $9.9$ & $6.0$ & $-5.5$ & $-2.3$ & $-3.2$ & $3.6$ & $0.08$ & $-0.12$ & $0.6$ & $4.6$ & $10.1$ \\
2022 & $-18.9$ & $5.9$ & $-2.4$ & $0.0$ & $-2.4$ & $3.6$ & $0.01$ & $-0.14$ & $3.5$ & $2.0$ & $-2.6$ \\
2023 & $25.4$ & $5.6$ & $2.2$ & $0.1$ & $2.1$ & $2.6$ & $0.00$ & $-0.22$ & $7.9$ & $14.7$ & $16.6$ \\
2024 & $-5.3$ & $5.5$ & $-1.3$ & $-1.7$ & $0.3$ & $3.2$ & $-0.10$ & $-0.28$ & $4.2$ & $2.0$ & $5.0$ \\
\bottomrule
\end{tabular}}}
\tabnote{Note: Correction: frozen specification (Student-$t$ noise), total and its persistence (Pers.) and
covariate (Cov.) parts. Persistence coef.: posterior mean of $\beta$ under Student-$t$ ($t$) and Gaussian
(Gauss.) noise. Forecast growth: the frozen specification, the Gaussian-noise candidate and the unanchored
GP. $^{a}$Shock year, not evaluated.}
\label{tab:vatmech}
\end{table}

\subsection{An exploratory revenue-adaptive rule}

Table~\ref{tab:explore} reports the analysis of Section~\ref{sec:vat} that was carried out after the test
run and is therefore exploratory. Panel (a) compares the frozen anchored GP with the unanchored GP revenue
by revenue on the development period, with Diebold--Mariano tests (Harvey--Leybourne--Newbold correction) on three losses, the Holm adjustment
over the seven revenues for absolute percentage error, and the inverse-MSE (Bates--Granger) weight on the
unanchored GP. Panel (b) scores two rules fixed from these development-period results alone. Rule A uses
the unanchored GP for each revenue whose development-period test favors it at the $5\%$ level, which
selects VAT$+$BT only, and the frozen anchored GP for the others. Rule B combines the two GPs with the
weights of panel (a); its predictive distribution is the Gaussian with the mean and variance of the linear
pool.

\begin{table}[H]
\tbl{Exploratory: development-period evidence and two revenue-adaptive rules.}
{\setlength{\tabcolsep}{3.5pt}\small\adjustbox{max width=\textwidth}{\begin{tabular}{@{}lrrrrrrr@{}}
\toprule
\multicolumn{8}{@{}l}{\emph{(a) Development period, 2005--2012 (49 revenue-years): anchored against unanchored GP}} \\
 & \multicolumn{2}{c}{MAPE (\%)} & \multicolumn{3}{c}{Diebold--Mariano $p$} & Holm $p$ & Weight on \\
\cmidrule(lr){2-3}\cmidrule(lr){4-6}
Revenue & Anchored & Unanch. & APE & Sq.\ error & CRPS & (APE) & unanch.\ GP \\
\midrule
Total tax & 9.89 & 9.46 & 0.862 & 0.539 & 0.755 & 1.000 & 0.59 \\
General budget revenue & 5.42 & 9.27 & 0.320 & 0.647 & 0.444 & 1.000 & 0.40 \\
VAT $+$ business tax$^{b}$ & 6.48 & 1.98 & 0.028 & 0.041 & 0.043 & 0.197 & 0.85 \\
Personal income tax & 6.30 & 8.63 & 0.419 & 0.580 & 0.489 & 1.000 & 0.41 \\
Corporate income tax & 13.70 & 13.54 & 0.977 & 0.688 & 0.955 & 1.000 & 0.58 \\
Excise & 13.99 & 21.77 & 0.233 & 0.657 & 0.317 & 1.000 & 0.45 \\
Customs & 8.04 & 6.73 & 0.749 & 0.581 & 0.424 & 1.000 & 0.61 \\
\midrule
\multicolumn{8}{@{}l}{\emph{(b) Test period, 2013--2024 (70 revenue-years; intervals on 49 points, pooled layer)}} \\
Forecaster & MAPE & MdAPE & CRPS & VAT$+$BT & IS & Diff.\ vs theta & $p$ \\
\midrule
Anchored GP (frozen) & 8.96 & 7.67 & 6.58 & 11.93 & 64.4 & $+0.75$ & 0.204 \\
Rule A: pretest & 8.50 & 7.59 & 6.29 & 8.70 & 63.2 & $+0.29$ & 0.642 \\
Rule B: combination & 9.01 & 7.13 & 6.51 & 8.79 & 68.6 & $+0.80$ & 0.182 \\
Unanchored GP & 10.33 & 7.71 & 7.57 & 8.70 & 77.6 & $+2.12$ & 0.009 \\
Theta & 8.21 & 5.78 & 5.90 & 9.54 & 63.3 & -- & -- \\
Random walk & 9.50 & 8.69 & 7.47 & 12.61 & 53.9 & $+1.28$ & 0.155 \\
\bottomrule
\end{tabular}}}
\tabnote{Note: Panel (a): MAPE and Diebold--Mariano $p$-values, anchored against unanchored GP, on the
seven development-period years of each revenue; the weight on the unanchored GP is inverse-MSE.
$^{b}$Selected by rule A. Panel (b): MAPE, MdAPE, CRPS and VAT$+$BT MAPE on the 70 test forecasts; IS is
the interval score of the pooled conformal layer on the 49 conformal evaluation points; the last two columns
give the difference in MAPE from theta and its pooled Diebold--Mariano $p$-value.}
\label{tab:explore}
\end{table}

\end{document}